%% file: main.tex
\documentclass[11pt]{article}

\input{packages}

\usepackage{authblk}
\input{macros}

\newif\ifanonymous
\anonymousfalse

\title{(Almost) Tight Bounds for Weighted Online Stochastic Matching}

\ifanonymous
  \author{Anonymous submission}
\else

\author[1]{Mahyar Afshinmehr\thanks{mahyar.afshinmehr@cs.ox.ac.uk}}
\author[2]{Arash Ashuri\thanks{aashuri@mpi-inf.mpg.de}}

\affil[1]{University of Oxford, UK}
\affil[2]{Max Planck Institute for Informatics, Germany}

\fi
\date{}

\begin{document}

\maketitle

\input{abstract}

\input{intro}

\input{prelims}

\input{free-disposal-lower}

\input{no-disposal-lower}

\input{no-disposal-upper}

\input{conclusion}

\bibliographystyle{alpha}
\bibliography{references}

\appendix

\input{appendix}

\end{document}

%% file: packages.tex
\usepackage[T1]{fontenc}
\usepackage[utf8]{inputenc}
\usepackage{lmodern}
\usepackage{microtype}

\usepackage[margin=1.1in]{geometry}

\usepackage{amsmath}
\usepackage{amssymb}
\usepackage{amsthm}
\usepackage{mathtools}

\usepackage[shortlabels]{enumitem}
\usepackage{booktabs}
\usepackage[font=small,labelfont=bf,hypcap=false]{caption}
\usepackage{capt-of}

\usepackage{xcolor}
\usepackage{tikz}
\usetikzlibrary{arrows.meta,calc,positioning,patterns,decorations.pathreplacing}

\usepackage[ruled,linesnumbered]{algorithm2e}

\usepackage[square,numbers]{natbib}
\usepackage[colorlinks=true,
    citecolor=green!50!black,
    linkcolor=blue,
    urlcolor=blue]{hyperref}
\usepackage[capitalise,nameinlink]{cleveref}

\usepackage[most]{tcolorbox}
  \newtcolorbox{updaterule}[1]{enhanced,unbreakable,colback=white,
    colframe=blue!30,colbacktitle=blue!12,coltitle=blue!45!black,
    fonttitle=\bfseries,title={#1},arc=1.5mm,
    segmentation style={solid,black!45}}

%% file: macros.tex
\newtheorem{theorem}{Theorem}[section]
\newtheorem{lemma}[theorem]{Lemma}

\newtheorem{observation}[theorem]{Observation}
\newtheorem{corollary}[theorem]{Corollary}
\newtheorem{fact}[theorem]{Fact}
\theoremstyle{definition}
\newtheorem{definition}[theorem]{Definition}
\theoremstyle{remark}
\newtheorem{remark}[theorem]{Remark}
\numberwithin{equation}{section}

\crefname{observation}{Observation}{Observations}
\Crefname{observation}{Observation}{Observations}
\crefname{fact}{Fact}{Facts}
\Crefname{fact}{Fact}{Facts}

\newcommand{\E}{\mathbb{E}}                  
\newcommand{\Prob}{\mathbb{P}}               
\newcommand{\R}{\mathbb{R}}                  
\newcommand{\one}{\mathbf{1}}                
\DeclareMathOperator{\Exp}{Exp}              
\DeclareMathOperator{\Pois}{Pois}            

\newcommand{\OPT}{\mathsf{OPT}}              
\newcommand{\ALG}{\mathsf{ALG}}              
\newcommand{\lex}{\mathrm{lex}}              

\definecolor{phaseI}{HTML}{257DE0}
\definecolor{phaseII}{HTML}{F47230}
\definecolor{phaseIII}{HTML}{00B894}

\setlist{itemsep=2pt,topsep=4pt}


%% file: abstract.tex
\begin{abstract}
    We study edge-weighted online stochastic matching. The offline vertices are known in advance, and online vertices with independently drawn types arrive over time and must be matched immediately. With free disposal, an offline vertex may later replace its match by a heavier online vertex; without disposal, every match is final. We consider Poisson arrivals, which are asymptotically equivalent to i.i.d.\ arrivals, and compare online policies with the expected offline optimum.
    
    With free disposal, we provide a $(1-e^{1-e})$-competitive policy, where $1-e^{1-e}\approx0.8206$, improving the previous best ratio of $0.706$~\cite{HSY22}. This ratio matches the upper bound of~\cite{CGPV25}, which holds even with unit weights, so it is optimal. Without disposal, we give a $0.7002$-competitive policy, improving the previous best ratio of $0.662$~\cite{Yan26}, and we show that no online policy is $0.70147$-competitive, improving the previous upper bound of $0.703$~\cite{HSY22}. Thus we close the gap with free disposal and almost close it without disposal, where the optimal ratio lies between $0.7002$ and $0.70147$. All our results carry over to i.i.d.\ arrivals as the number of arrivals grows.
\end{abstract}

%% file: intro.tex
\section{Introduction}\label{sec:intro}

Online bipartite matching is a fundamental problem in online algorithms, with online advertising as a leading application. The offline vertices, such as advertisers, are known in advance. The online vertices, such as ad impressions, arrive one at a time and reveal their edges upon arrival, and each of them must be matched to a neighbor or turned away immediately and irrevocably. Karp, Vazirani and Vazirani~\cite{KVV90} showed that their Ranking algorithm achieves a competitive ratio of $1-1/e$ against adversarial arrivals, which is optimal, and Aggarwal, Goel, Karande and Mehta~\cite{AGKM11} extended this guarantee to weights on the offline vertices. Weights on the edges are harder: an offline vertex may be matched to a light online vertex just before a heavy one arrives, so no online algorithm has a constant competitive ratio against adversarial arrivals. This motivates the free disposal model of Feldman, Korula, Mirrokni, Muthukrishnan and P\'al~\cite{FKMMP09}, in which an offline vertex may accept a heavier online vertex later and discard the one it holds.

In many applications, the arrivals follow a distribution that can be estimated from historical data. This motivates online stochastic matching, introduced by Feldman, Mehta, Mirrokni and Muthukrishnan~\cite{FMMM09}, in which the types of the online vertices are independent draws from a known distribution. They showed that this knowledge makes it possible to beat the ratio $1-1/e$ for unweighted matching when the expected number of arrivals of every type is an integer. They also gave the Suggested Matching algorithm for unweighted matching, whose direct extension to edge weights is $(1-1/e)$-competitive~\cite{Yan24}. A long line of work~\cite{BK10,MOS12,JL14,BSSX20,HS21,TWW22,HSY22} improved these guarantees and removed the integrality assumption, culminating in a ratio of $0.716$ for unweighted and vertex-weighted matching~\cite{HSY22}. In parallel, impossibility results~\cite{FMMM09,BK10,MOS12} brought the upper bound down to $0.823$~\cite{MOS12}. Recently, Chierichetti, Giacchini, Panconesi and Vattani~\cite{CGPV25} proved an upper bound of $1-e^{1-e}\approx0.8206$, and D\"utting, Feldman and Molina~\cite{DFM26} gave a policy that achieves this ratio for unweighted matching. Their key tool is an exact correspondence between matching with Poisson arrivals and scheduling jobs with independent exponential demands, which preserves the expected offline optimum. 

Edge weights capture settings in which the value of a match depends on both of its endpoints. With free disposal, Huang, Shu and Yan~\cite{HSY22} gave a $0.706$-competitive algorithm, the best ratio known before this work. Without disposal, the problem is strictly harder: Huang, Shu and Yan~\cite{HSY22} also showed that no online algorithm is $0.703$-competitive. Ratios above $1-1/e$ were first obtained without disposal under integral arrival rates~\cite{HMZ11,BSSX20}, then for arbitrary rates by Yan~\cite{Yan24} and by Qiu, Feng, Zhou and Wu~\cite{QFZW23}, and the best known ratio is $0.662$~\cite{Yan26}. These three algorithms for arbitrary rates are analyzed against the Jaillet--Lu linear program~\cite{JL14}, a relaxation of the offline optimum, and Yan~\cite{Yan26} showed that no online algorithm is $0.663$-competitive against this relaxation. D\"utting, Feldman and Molina~\cite{DFM26} extended their offline correspondence to edge weights but left the online problem open.

In this paper, we determine the optimal competitive ratio of edge-weighted online stochastic matching with free disposal, and we narrow it down to an interval of length less than $0.0013$ without disposal.

\subsection{Our Contributions}\label{sec:contributions}

We work in the Poisson arrival model, which we define formally in \Cref{sec:model}. There are $m$ offline vertices. Every online vertex has a type $S\subseteq[m]$, its set of neighbors, and its edge to an offline vertex $i\in S$ has weight $w_{i,S}\ge0$. Online vertices of type $S$ arrive during the time horizon $[0,1]$ at the points of a Poisson process of intensity $\lambda_S$, independently across types.\footnote{Several online types with a common neighborhood and different weights reduce to this setting: attach to each of them a private offline vertex through an edge of weight zero. This changes neither the rewards available to online policies nor the offline benchmark.} An online policy knows the instance $(m,\boldsymbol\lambda,\mathbf w)$, but not the arrivals. Without disposal, an offline vertex can be matched only once, and its match is final. With free disposal, an offline vertex can receive online vertices repeatedly, and it keeps the heaviest one. We compare the expected reward $\ALG$ of a policy with the expected maximum weight $\E\big[\OPT^{\mathrm{Pois}}_{\mathbf w}(\mathbf N)\big]$ of a matching in the realized graph, where $\mathbf N=(N_S)_{S\subseteq[m]}$ counts the arrivals of every type. A policy is $\Gamma$-competitive if $\ALG\ge\Gamma\cdot\E\big[\OPT^{\mathrm{Pois}}_{\mathbf w}(\mathbf N)\big]$ on every instance, and the optimal competitive ratio is the supremum of all $\Gamma$ for which a $\Gamma$-competitive policy exists.

\paragraph{Poisson and i.i.d.\ arrivals.} In the original model of~\cite{FMMM09}, which we call the i.i.d.\ model, exactly $n$ online vertices arrive one after another, and their types are independent draws from a known distribution $\boldsymbol\mu=(\mu_S)_{S\subseteq[m]}$, which may give positive probability to the type $\varnothing$ without neighbors. Let $\OPT_n$ be the expected maximum weight of a matching in the realized graph. Competitive ratios for $n$ arrivals are defined as above, with $\OPT_n$ in place of $\E\big[\OPT^{\mathrm{Pois}}_{\mathbf w}(\mathbf N)\big]$. An instance of the i.i.d.\ model corresponds to the instance of the Poisson model with intensities $\lambda_S=n\mu_S$, whose total intensity is $n$. As $n$ grows, the two instances become equivalent. First, their expected offline optima satisfy $(1-o(1))\,\OPT_n\le\E\big[\OPT^{\mathrm{Pois}}_{\mathbf w}(\mathbf N)\big]\le\OPT_n$~\cite[Theorem~1]{HS21}; see~\cite[Lemma~17]{Yan26} for edge weights. Second, every online policy for one of the two instances can be simulated by an online policy for the other, whose expected reward is at least $1-o(1)$ times as large, up to an additive loss of $o(1)\cdot\OPT_n$~\cite[Lemmas~18 and~19]{Yan26}. Here $o(1)$ stands for a quantity that tends to $0$ as $n\to\infty$, uniformly over the instances. Huang and Shu~\cite{HS21} proved a similar comparison for policies that satisfy an approximate monotonicity condition, and Yan~\cite{Yan26} proved both simulations for all online policies. These results are stated without disposal, but their proofs also apply with free disposal.\footnote{The proofs simulate a policy on a random subset of the arrivals and ignore the arrivals after a fixed number. They only use two properties of the reward, both of which also hold with free disposal. First, if every arrival belongs to the subset with probability $q$, independently of the run of the policy, then keeping only the assignments of arrivals in the subset keeps at least a $q$ fraction of the expected reward. Second, the reward added by the arrivals after any point is at most the maximum weight of a matching between the offline vertices and these arrivals.} Consequently, every lower bound on the competitive ratio in the Poisson model holds in the i.i.d.\ model with $n$ arrivals up to an additive $o(1)$, and so does every upper bound, as we explain after \Cref{cor:intro-irr-iid}. It therefore suffices to study the Poisson model, which is also more convenient for the analysis. We state our results in the Poisson model and then translate them to the i.i.d.\ model. \Cref{tab:results} summarizes them.

\begin{table}[t]
\centering
\small
\renewcommand{\arraystretch}{1.25}
\begin{tabular}{@{}lll@{}}
\toprule
 & Algorithms & Hardness\\
\midrule
Edge-weighted, free disposal & $0.706$~\cite{HSY22} $\to$ $\boldsymbol{1-e^{1-e}}$ (\S\ref{sec:fd}) & $1-e^{1-e}$~\cite{CGPV25}\\
Edge-weighted, no disposal & $0.662$~\cite{Yan26} $\to$ $\mathbf{0.7002}$ (\S\ref{sec:irr}) & $0.703$~\cite{HSY22} $\to$ $\mathbf{0.70147}$ (\S\ref{sec:irr-ub})\\
\bottomrule
\end{tabular}
\caption{Competitive ratios of edge-weighted online stochastic matching with arbitrary arrival rates, in the Poisson model and, asymptotically, in the i.i.d.\ model. Algorithmic results are rounded down and hardness results are rounded up, and our results are in bold. Here $1-e^{1-e}\approx0.8206$.}
\label{tab:results}
\end{table}

\paragraph{Free disposal.} Our first result settles the free disposal setting.

\begin{theorem}[see \Cref{thm:fd-lb}]\label{thm:intro-fd}
With free disposal, there is a $(1-e^{1-e})$-competitive online policy for the Poisson arrival model. Hence the optimal competitive ratio with free disposal is $1-e^{1-e}\approx0.8206$ for Poisson arrivals.
\end{theorem}

    The matching upper bound is the impossibility result of~\cite{CGPV25} for unweighted matching, which carries over to the Poisson model by the equivalence of the two models (see also~\cite[Theorem~1.1]{DFM26}): with unit weights, assigning an online vertex to an offline vertex that already holds one gains nothing, so free disposal does not help. \Cref{thm:intro-fd} improves the previous best ratio of $0.706$~\cite{HSY22}, and it shows that, with free disposal, arbitrary edge weights are not harder than unit weights. The same holds for i.i.d.\ arrivals.
    
\begin{corollary}\label{cor:intro-fd-iid}
With free disposal, the optimal competitive ratio for i.i.d.\ arrivals is asymptotically $1-e^{1-e}$ as the number of arrivals grows.
\end{corollary}

\paragraph{Without disposal.} Without disposal, we give a policy whose ratio is within $0.0013$ of the optimal competitive ratio.

\begin{theorem}[see \Cref{thm:irr-lb}]\label{thm:intro-irr-lb}
Without disposal, there is a $0.7002$-competitive online policy for the Poisson arrival model.
\end{theorem}

\begin{theorem}[see \Cref{thm:irr-ub}]\label{thm:intro-irr-ub}
Without disposal, no online policy is $0.70147$-competitive for the Poisson arrival model: there is an instance on which every online policy satisfies $\ALG<0.70147\cdot\E\big[\OPT^{\mathrm{Pois}}_{\mathbf w}(\mathbf N)\big]$.
\end{theorem}

Hence the optimal competitive ratio without disposal lies between $0.7002$ and $0.70147$. \Cref{thm:intro-irr-lb} improves the previous best ratio of $0.662$~\cite{Yan26}. \Cref{thm:intro-irr-ub} improves the previous upper bound of $0.703$~\cite{HSY22}. Together with \Cref{thm:intro-fd}, it shows that the ability to discard is worth about $0.12$ in the optimal competitive ratio, which is at most $0.70147$ without disposal and equals $1-e^{1-e}\approx0.8206$ with free disposal.

\begin{corollary}\label{cor:intro-irr-iid}
Without disposal, the optimal competitive ratio for i.i.d.\ arrivals is asymptotically between $0.7002$ and $0.70147$ as the number of arrivals grows.
\end{corollary}

The lower bounds of \Cref{cor:intro-fd-iid,cor:intro-irr-iid} follow from \Cref{thm:intro-fd,thm:intro-irr-lb} by the equivalence of the two models, and the upper bound of \Cref{cor:intro-fd-iid} is that of~\cite{CGPV25}. For the upper bound of \Cref{cor:intro-irr-iid}, note that online vertices of the type $\varnothing$ change neither the rewards of online policies nor the offline optimum. So, for every $n$ larger than the total intensity of the instance of \Cref{thm:intro-irr-ub}, adding online vertices of the type $\varnothing$ to this instance gives an instance of total intensity $n$ on which every online policy satisfies $\ALG\le0.70147\cdot\E\big[\OPT^{\mathrm{Pois}}_{\mathbf w}(\mathbf N)\big]$. The equivalence of the two models carries this bound to the corresponding i.i.d.\ instance with $n$ arrivals, up to an additive $o(1)$.

\subsection{Further Related Work}\label{sec:related}
We refer to the survey of Huang, Tang and Wajc~\cite{HTW24} for more on online matching.

\paragraph{Free disposal with adversarial arrivals.} For edge weights with free disposal, the greedy algorithm, which assigns every online vertex to the neighbor where it gains the most, is $1/2$-competitive against adversarial arrivals. Fahrbach, Huang, Tao and Zadimoghaddam~\cite{FHTZ20} were the first to beat this ratio, with a ratio of $0.5086$. Their key tool is online correlated selection, which makes the random choices of the algorithm negatively correlated. Subsequent work refined this tool~\cite{SA21,GHHNYZ21} and improved the ratio to $0.5368$~\cite{BC21}, and Farhadi and Hajiaghayi~\cite{FH26} recently achieved $0.556195$. Concurrently and independently, Huang, Patton, Yang, and Zhao \cite{HPYZ26} improved this ratio to $0.556297$.

\paragraph{Other adversarial and random order arrivals.} Online primal-dual analyses~\cite{BJN07,DJK13,DHKMY16} give simple proofs and extensions of the ratio $1-1/e$ of~\cite{KVV90,AGKM11}. For the AdWords problem, Mehta, Saberi, Vazirani and Vazirani~\cite{MSVV07} achieved $1-1/e$ when the bids are small, Huang, Zhang and Zhang~\cite{HZZ20} beat the ratio $1/2$ for general bids, and Devanur, Jain, Sivan and Wilkens~\cite{DJSW19} achieved $1-\varepsilon$ with stochastic arrivals and small bids. When the online vertices arrive in random order and their number is known in advance, Peng and Tang~\cite{PT26} recently achieved a ratio of $0.698$ for vertex weights, and hence for unweighted matching, improving the previous ratios of $0.696$ for unweighted matching~\cite{GM08,MY11} and $0.686$ for vertex weights~\cite{HTWZ19,JW21,PT25}. For edge weights without disposal, $1/e$ is optimal in random order~\cite{KRTV13}.

\paragraph{Unknown distributions.} When the types are drawn from a distribution that the algorithm does not know, Ranking beats $1-1/e$~\cite{KMT11}, and Mahdian and Yan~\cite{MY11} achieved $0.696$. D\"utting, Feldman and Molina~\cite{DFM26} showed that the optimal ratio for the unweighted problem in this setting is strictly smaller than $1-e^{1-e}$, the optimal ratio for a known distribution.

\paragraph{Integral arrival rates.} Much of the early work on online stochastic matching assumes that the expected number of arrivals of every type is an integer~\cite{FMMM09,BK10,HMZ11}. Under this assumption, ratios of $0.7299$ for unweighted matching~\cite{MOS12,JL14,BSSX20} and $0.725$ for vertex weights~\cite{JL14} were obtained, and Xu~\cite{Xu25} improved the ratio for vertex weights to $0.7341$ by an analysis based on systems of ordinary differential equations; see also~\cite{TAT18}. The best known ratio for edge weights without disposal under this assumption is $0.705$~\cite{HMZ11,BSSX20}, and the upper bound of $0.703$~\cite{HSY22} shows that edge weights without disposal are strictly harder for arbitrary arrival rates than for integral ones. 

\paragraph{Relaxations and offline statistics.} Most algorithms for online stochastic matching compare with a linear programming relaxation of the offline optimum, such as the Jaillet--Lu linear program~\cite{JL14} or the Natural linear program of Huang and Shu~\cite{HS21} (see also~\cite{TAT18}), and use its solution to offer each online vertex one or two candidate neighbors, in the spirit of the power of two choices in load balancing~\cite{ABKU94,Mit01}. Huang, Shu and Yan~\cite{HSY22} showed the power of more choices, and proved that $0.706$ is the best ratio against the Jaillet--Lu linear program for unweighted matching, for vertex weights and for edge weights with free disposal. For edge weights without disposal, Yan~\cite{Yan26} showed that the best ratio against this linear program lies between $0.662$ and $0.663$. Other algorithms use statistics of the offline optimum~\cite{MOS12,TWW22}, and Kesselheim, Molinaro, Patton and Singla~\cite{KMPS26} develop a general framework of online algorithms that follow the conditional expectation of an offline optimal solution.

\subsection{Organization}
\Cref{sec:prelims} contain the preliminaries: the model, the scheduling benchmark of~\cite{DFM26}, and the routing rule that both of our policies use. \Cref{sec:fd} proves \Cref{thm:intro-fd}, \Cref{sec:irr} proves \Cref{thm:intro-irr-lb}, and \Cref{sec:irr-ub} proves \Cref{thm:intro-irr-ub}. Omitted proofs are in the appendix.

%% file: prelims.tex
\section{Preliminaries}\label{sec:prelims}

\subsection{Matching with Poisson Arrivals}\label{sec:model}

We consider a bipartite graph between a set of offline vertices and a set of online vertices. The offline vertices are $[m]:=\{1,\dots,m\}$; they are present from the start. The online vertices are not known in advance; they arrive one at a time during the time horizon $[0,1]$. Each online vertex has a \emph{type} $S\subseteq[m]$: it is adjacent exactly to the offline vertices in $S$, and the edge between it and $i\in S$ has weight $w_{i,S}\ge0$. The type thus determines both the neighborhood of an online vertex and the weights of its edges, and online vertices of the same type are interchangeable. There are $2^m$ possible types. The unweighted problem is the special case in which $w_{i,S}=1$ for every type $S$ and every $i\in S$.\footnote{Several online types with a common neighborhood and different weights reduce to this setting as discussed in \Cref{sec:contributions}.}

For each type $S\subseteq[m]$, online vertices of type $S$ arrive at the points of a Poisson process on $[0,1]$ with intensity $\lambda_S\ge0$, and the processes of different types are independent. An \emph{instance} is the triple $(m,\boldsymbol\lambda,\mathbf w)$, where $\boldsymbol\lambda=(\lambda_S)_{S\subseteq[m]}$ are the intensities and $\mathbf w=(w_{i,S})_{S\subseteq[m],\,i\in S}$ are the weights. The instance is known in advance, but the arrivals are not. Let $V$ be the random set of online vertices that arrive during $[0,1]$, and let $G$ be the realized bipartite graph between $[m]$ and $V$, in which every $v\in V$ of type $S$ is joined to each $i\in S$ by an edge of weight $w_{i,S}$.

Let $N_S$ be the number of online vertices of type $S$ in $V$, and let $\mathbf N=(N_S)_{S\subseteq[m]}$ be the vector of realized type counts. The counts are independent, with $N_S\sim\Pois(\lambda_S)$. For $A\subseteq[m]$, the online vertices adjacent to at least one vertex of $A$ arrive at total intensity $\Lambda(A)$, and their number is $N(A)$, where
\[
\Lambda(A):=\sum_{S:\,S\cap A\neq\varnothing}\lambda_S,\qquad N(A):=\sum_{S:\,S\cap A\neq\varnothing}N_S .
\]
By superposition of independent Poisson processes, $N(A)\sim\Pois(\Lambda(A))$. For $z\in\R^m_+$ and $A\subseteq[m]$, we write $z(A):=\sum_{i\in A}z_i$, and we write $\one_A\in\{0,1\}^m$ for the indicator vector of $A$, $\one=\one_{[m]}$ for the all-ones vector, and $\one_i=\one_{\{i\}}$ for the $i$-th unit vector.

\paragraph{Online policies.} When an online vertex arrives, an online policy learns its type $S$ and decides immediately, once and for all, whether to turn it away or to assign it to some offline vertex $i\in S$. The decision may use the instance, the arrival time, everything the policy has observed and decided so far, and random bits that are independent of the arrivals; it may not use future arrivals. The effect of an assignment to $i$ depends on the model.
\begin{itemize}
\item \emph{Without disposal.} Each offline vertex accepts at most one online vertex. Assignments are allowed only to vertices $i\in S$ that are still unmatched; such an assignment earns $w_{i,S}$, and $i$ remains matched until the end of the horizon. The assignments of the policy form a matching in $G$, and its reward is the weight of this matching.
\item \emph{With free disposal.} Assignments are allowed to every $i\in S$, whether or not $i$ already holds an online vertex. Each offline vertex holds at most one online vertex at a time: whenever $i$ receives a new one, it keeps the heavier of the new and the held vertex and permanently discards the other. The vertices held at time $1$ form a matching in $G$, and the reward is its weight; equivalently, each offline vertex $i$ earns the largest weight $w_{i,S}$ among the online vertices it has received, and $0$ if it has received none.
\end{itemize}
We denote by $\ALG$ the expected reward of a policy, where the expectation is over the arrivals and the random bits of the policy.

\paragraph{The offline benchmark and competitive ratio.} We compare online policies with an offline optimum that sees the whole graph $G$ before it chooses a matching. Since online vertices of the same type are interchangeable, the maximum weight of a matching in $G$ depends only on the counts $\mathbf N$, and it equals
\[
\OPT^{\mathrm{Pois}}_{\mathbf w}(\mathbf N):=\max_{x\ge0}\Bigg\{\sum_{S\subseteq[m]}\sum_{i\in S}w_{i,S}\,x_{i,S}\ :\ \sum_{i\in S}x_{i,S}\le N_S\ \ \forall S\subseteq[m],\ \ \sum_{S\ni i}x_{i,S}\le1\ \ \forall i\in[m]\Bigg\}.
\]
The variable $x_{i,S}$ counts the online vertices of type $S$ that are matched to $i$. The first family of constraints limits each type to the vertices that actually arrived, and the second lets each offline vertex be used once. By the integrality of the bipartite matching polytope we know that this linear program admits an integral optimum. For the unweighted setting, we write $\OPT^{\mathrm{Pois}}(\mathbf N)$ for this value, the size of a maximum matching in $G$. The same benchmark serves both without and with free disposal models. For $\Gamma\in[0,1]$, a policy is \emph{$\Gamma$-competitive} if $\ALG\ \ge\ \Gamma\cdot\E\big[\OPT^{\mathrm{Pois}}_{\mathbf w}(\mathbf N)\big]$ on every instance $(m,\boldsymbol\lambda,\mathbf w)$. 


\subsection{Scheduling with Exponential Service Demands}\label{sec:scheduling}
    
    D\"utting, Feldman and Molina~\cite{DFM26} relate the matching problem of \Cref{sec:model} to a scheduling problem with random service demands, in which the offline vertices are jobs and the online types are servers. We describe its weighted version, following the setup of their paper. We allow general gains in place of the weights, as our algorithms use the problem with other gains, too.
    
    \paragraph{Jobs and servers.} Each offline vertex $i\in[m]$ is a job with a random service demand $Z_i$. The demands $Z_1,\dots,Z_m$ are independent, and $Z_i\sim\Exp(1)$; we write $\mathbf Z=(Z_i)_{i\in[m]}$. Each type $S\subseteq[m]$ is a server that can work only on the jobs in $S$, at total rate at most $\lambda_S$, during the horizon $[0,1]$. Fix nonnegative \emph{gains} $g=(g_{i,S})_{S\subseteq[m],\,i\in S}$: every unit of work that server $S$ performs on job $i\in S$ earns $g_{i,S}$. A job absorbs at most its demand: once job $i$ has received $Z_i$ units of work in total, it is complete and receives no further service. The scheduling counterpart of the matching problem has the weights as gains, $g=\mathbf w$, so that a unit of work of server $S$ on job $i$ earns the weight of the edge between offline vertex $i$ and an online vertex of type $S$.
    
    \paragraph{Schedules.} A schedule specifies, at each time $t\in[0,1]$, the rate $r_{i,S}(t)\ge0$ at which server $S$ works on job $i\in S$, subject to $\sum_{i\in S}r_{i,S}(t)\le\lambda_S$ for every server $S$, and to $r_{i,S}(t)=0$ once job $i$ is complete, that is, once the work $\sum_{S\ni i}\int_0^tr_{i,S}(u)\,du$ that it has received reaches its demand. An online scheduler is nonanticipating: at each time it knows which jobs are complete, but not the remaining demands of the others. Its reward is the total gain of the work performed, where work on a job that has not completed by time $1$ also counts, i.e., $\sum_{S\subseteq[m]}\sum_{i\in S}g_{i,S}\,x_{i,S}$, where $x_{i,S}=\int_0^1r_{i,S}(t)\,dt$ is the total work that server $S$ performs on job $i$ over the horizon.

\paragraph{The offline benchmark.} A scheduler that knows the demands $z\in\R^m_+$ in advance can earn
\[
\OPT^{\mathrm{Exp}}_{g}(z):=\max_{x\ge0}\Bigg\{\sum_{S\subseteq[m]}\sum_{i\in S}g_{i,S}\,x_{i,S}\ :\ \sum_{i\in S}x_{i,S}\le\lambda_S\ \ \forall S\subseteq[m],\ \ \sum_{S\ni i}x_{i,S}\le z_i\ \ \forall i\in[m]\Bigg\}.
\]
Here $x_{i,S}$ is the total work that server $S$ performs on job $i$ over the horizon. The first family of constraints holds because server $S$ works at rate at most $\lambda_S$ for one unit of time, and the second because job $i$ absorbs at most $z_i$ units of work. Conversely, every feasible $x$ is carried out by the schedule with the constant rates $r_{i,S}(t)=x_{i,S}$.

With the weights as gains, this program is similar to the matching benchmark $\OPT^{\mathrm{Pois}}_{\mathbf w}(\mathbf N)$ of \Cref{sec:model}: the realized counts $N_S$ of the online types are replaced by their means $\lambda_S$, and the bound $1$ on the use of each offline vertex is replaced by the demand $z_i$.

\begin{theorem}[{\cite[Theorem~H.1]{DFM26}}]\label{thm:dfm}
Let $(m,\boldsymbol\lambda,\mathbf w)$ be an instance, with intensities $\lambda_S\ge0$ and weights $w_{i,S}\ge0$. Let $\mathbf N=(N_S)_{S\subseteq[m]}$ have independent coordinates $N_S\sim\Pois(\lambda_S)$, and let $\mathbf Z=(Z_i)_{i\in[m]}$ have independent coordinates $Z_i\sim\Exp(1)$. Then
\[
\E\big[\OPT^{\mathrm{Pois}}_{\mathbf w}(\mathbf N)\big]=\E\big[\OPT^{\mathrm{Exp}}_{\mathbf w}(\mathbf Z)\big].
\]
\end{theorem}

For unit weights, this is the unweighted Poisson--exponential duality of~\cite[Theorem~3.1]{DFM26}. As noted in~\cite{DFM26}, the equality also covers online types that share a neighborhood but carry different weights, since each of them can be treated as a separate type.

\subsection{From the Benchmark to Online Policies}\label{sec:policies}

Whenever an online vertex arrives, our algorithms solve the offline scheduling benchmark $\OPT^{\mathrm{Exp}}_{g}(z)$ for gains $g$ and demands $z$ that depend on the arrival time and on the decisions made so far, and they use its solution to decide on the arrival. This subsection records the properties of the benchmark that we use, fixes one optimal solution, and describes how this solution determines the decision. We index the variables of the benchmark by the \emph{pairs} $(i,S)$ with $i\in S$, and we use the language of the scheduling problem: $x_{i,S}$ is the work of server $S$ on job $i$, $\sum_{i\in S}x_{i,S}$ is the \emph{work of server} $S$, and $\sum_{S\ni i}x_{i,S}$ is the \emph{work received by job} $i$. We say that $x$ is \emph{feasible for $z$} if it satisfies the constraints of $\OPT^{\mathrm{Exp}}_{g}(z)$. The maximum is attained, since $x=0$ is feasible and every feasible $x$ satisfies $0\le x_{i,S}\le\lambda_S$.

\begin{lemma}\label{lem:tp}
For all nonnegative gains $g$ and demands $z,z'\in\R^m_+$:
\begin{enumerate}[label=(\alph*)]
\item $\OPT^{\mathrm{Exp}}_{g}(z)$ is nondecreasing in each coordinate of $z$ and concave in $z$, and
\[
\big|\OPT^{\mathrm{Exp}}_{g}(z)-\OPT^{\mathrm{Exp}}_{g}(z')\big|\ \le\ \max_{S,\,i\in S}g_{i,S}\cdot\sum_i|z_i-z'_i| ;
\]
\item $\OPT^{\mathrm{Exp}}_{g}(z)\le\sum_S\lambda_S\max_{i\in S}g_{i,S}$.
\end{enumerate}    
\end{lemma}

\begin{lemma}[Submodularity]\label{lem:submod}
For all nonnegative gains $g$ and demands $z,z'\in\R^m_+$,
\[
\OPT^{\mathrm{Exp}}_{g}(z)+\OPT^{\mathrm{Exp}}_{g}(z')\ \ge\ \OPT^{\mathrm{Exp}}_{g}(z\vee z')+\OPT^{\mathrm{Exp}}_{g}(z\wedge z'),
\]
where $z\vee z'$ and $z\wedge z'$ are the coordinatewise maximum and minimum of $z$ and $z'$. Moreover, $\OPT^{\mathrm{Exp}}_{g}(z)$ is the minimum of finitely many affine functions of $z$.    
\end{lemma}

    \paragraph{The lexicographic optimal solution.} The benchmark can have many optimal solutions, and our policies pick one by a fixed rule. Fix an order $e_1,e_2,\dots,e_K$ of the pairs. For nonnegative gains $g$ and demands $z\in\R^m_+$, the \emph{lexicographic optimal solution} $x^{g}(z)$ is the optimal solution of $\OPT^{\mathrm{Exp}}_{g}(z)$ that vanishes on the pairs with zero gain and, among all such optimal solutions, lexicographically maximizes $(x_{e_1},x_{e_2},\dots,x_{e_K})$. It exists and is unique: setting the entries on pairs with zero gain to zero keeps any optimal solution feasible and optimal, so these optimal solutions form a nonempty polytope, and maximizing $x_{e_1}$ over it, then $x_{e_2}$ over the maximizers, and so on, leaves a single point.

\begin{lemma}\label{lem:lex}
    For all nonnegative gains $g$, demands $z\in\R^m_+$, offline vertices $i$ and $\delta\ge0$:
\begin{enumerate}[label=(\alph*)]
\item $x^{g}_{i,S}(z+\delta\one_i)\ge x^{g}_{i,S}(z)$ for every type $S\ni i$;
\item $\big|x^{g}_e(z+\delta\one_i)-x^{g}_e(z)\big|\le\delta$ for every pair $e$.
\end{enumerate}
In particular, $x^{g}(z)$ is continuous in $z$.
\end{lemma}

\begin{definition}[Routing rule]\label{def:routing}
Given gains $g$ and demands $z$, let $x=x^{g}(z)$ be the lexicographic optimal solution. When an online vertex of type $S$ arrives, assign it to $i\in S$ with probability $x_{i,S}/\lambda_S$, and turn it away with the remaining probability $1-\sum_{i\in S}x_{i,S}/\lambda_S$.
\end{definition}

The probabilities are well defined, because $\sum_{i\in S}x_{i,S}\le\lambda_S$, and types with $\lambda_S=0$ never arrive. Since $x$ vanishes on pairs with zero gain, no arrival is assigned along a pair that gains nothing. Online vertices of type $S$ arrive at rate $\lambda_S$, and each is sent to $i$ with probability $x_{i,S}/\lambda_S$, independently of everything else. By the splitting property of Poisson processes, the assignments from type $S$ to $i$ form a Poisson process of rate exactly $x_{i,S}$. In the language of the scheduling problem, routing is the counterpart of server $S$ working on job $i$ at rate $x_{i,S}$. 

\paragraph{State of routing policies.} Both of our algorithms keep a \emph{state} $X(t)$ with the following properties:
\begin{enumerate}
  \item $X(t)$ takes finitely many values, and it changes only when an online vertex is assigned;
  \item for every state $X$, offline vertex $i$ and type $S\ni i$, there is a state $X^{i,S}$ such that, whenever an online vertex of type $S$ is assigned to $i$ in state $X$, the new state is $X^{i,S}$;
  \item in state $X$ at time $t$, the algorithm applies the routing rule (\Cref{def:routing}) with gains $g(X)$ and demands $z(t,X)$, using fresh random bits, where $z(t,X)$ is bounded and piecewise continuous in $t$.
\end{enumerate}
    With free disposal, the state is the vector of weights held at the offline vertices, and an assignment to $i$ replaces the $i$-th entry by the heavier of the held and the new weight. Without disposal, the state consists of the set of free offline vertices and the weights earned at the offline vertices, and an assignment of a type-$S$ vertex to $i$ removes $i$ from the free set and records the weight $w_{i,S}$ at $i$. In both cases the new state depends only on $X$, $i$ and $S$, as (2) requires. By (3), the algorithm uses the rates $x(t,X)=x^{g(X)}(z(t,X))$, which are bounded, since $x_{i,S}\le\lambda_S$, and piecewise continuous in $t$, since $x^{g(X)}$ is continuous (\Cref{lem:lex}) and $z(t,X)$ is piecewise continuous in $t$.

\begin{observation}\label{obs:rates}
    For every algorithm with properties (1)--(3), $X$ is a time-inhomogeneous Markov chain that moves from $X$ to $X^{i,S}$ at rate $x_{i,S}(t,X)$. In particular, vertex $i$ receives assignments at total rate $\sum_{S\ni i}x_{i,S}(t,X)\le z_i(t,X)$.
\end{observation}

For a Markov chain $X(t)$ and a function $\phi(t,X)$ that is continuously differentiable in $t$, the generator $\mathcal L$ of the chain gives the instantaneous expected rate of change of $\phi(t,X(t))$, conditional on the current state:
\[
(\mathcal L\phi)(t,X)=\lim_{\delta\to0^+}\frac{\E\big[\phi(t+\delta,X(t+\delta))\,\big|\,X(t)=X\big]-\phi(t,X)}{\delta}.
\]

Whenever $\Pr[X(t)=X]=0$, we set $(\mathcal L\phi)(t,X)=0$ by convention. 

\begin{lemma}[Generator]\label{lem:generator}
Let $\phi(t,X)$ be continuously differentiable in $t$. For every state $X$ and every $t\in[0,1)$ such that
$\Pr[X(t)=X]>0$ and the rates $x(\cdot,X)$ are
continuous at $t$,,
\begin{equation}\label{eq:generator}
(\mathcal L\phi)(t,X)=\partial_t\phi(t,X)+\sum_S\sum_{i\in S}x_{i,S}(t,X)\big(\phi(t,X^{i,S})-\phi(t,X)\big).
\end{equation}
\end{lemma}

We utilize the celebrated \emph{Dynkin's formula} (see \cite{Davis84}) that integrates this expected rate of change.

\begin{fact}[Dynkin's formula]\label{fact:dynkin}
Let $X(t)$, $t\in[0,1]$, be a Markov chain with finitely many states and bounded, piecewise continuous rates. Then, for every function $\phi(t,X)$ that is continuously differentiable in $t$,
\[
\E\big[\phi(1,X(1))\big]-\E\big[\phi(0,X(0))\big]=\E\Big[\int_0^1(\mathcal L\phi)(t,X(t))\,dt\Big].
\]
\end{fact}

\begin{remark}
    Since the rates are piecewise continuous, \eqref{eq:generator} holds for all but finitely many $t$; at the remaining $t$, the same proof gives \eqref{eq:generator} with the right limits $x_{i,S}(t^+,X)$ in place of $x_{i,S}(t,X)$. This suffices for Dynkin's formula above, in which $\mathcal L\phi$ appears only inside an integral over $t$.
\end{remark}

%% file: free-disposal-lower.tex
\section{Free Disposal}\label{sec:fd}

In this section, we give an online policy that matches the upper bound of $1-e^{1-e}$ for the free disposal setting. With free disposal, an offline vertex can always be upgraded, so a policy can afford to assign an arrival to a vertex that already holds a lighter online vertex. Our policy routes each arrival by the lexicographic optimal solution of the offline scheduling benchmark, with the improvements over the weights currently held as gains, and with demand $e^t$ at every offline vertex at time $t$.

\subsection{The Policy}\label{sec:fd-policy}

Our policy keeps track of the state of the system at any time $t$. The state of our policy at time $t\in[0,1]$ is the vector $c(t)\in\R^m_+$ of held weights, that is, the state $X(t)$ of \Cref{sec:policies}: its $i$-th entry $c_i(t)$ is the weight of the online vertex that $i$ holds at time $t$, or $0$ if $i$ holds none. Initially, $c(0)=0$. In a state $c$, the residual gain of a pair $(i,S)$ is $g_{i,S}(c)=(w_{i,S}-c_i)^+$, the improvement that an online vertex of type $S$ brings when it is assigned to $i$. We write $g(c)=(g_{i,S}(c))_{S\subseteq[m],\,i\in S}$, so that $g(0)=\mathbf w$. When an online vertex arrives at time $t$ in state $c$, \Cref{alg:fd} applies the routing rule of \Cref{def:routing} with the gains $g(c)$ and the demand $e^t$ at every offline vertex, that is, with the rates $x(t,c)=x^{g(c)}(e^t\one)$. Since the lexicographic optimal solution vanishes on pairs with zero gain, a vertex $i$ that is chosen for an online vertex of type $S$ satisfies $w_{i,S}>c_i$. So $i$ discards the lighter online vertex it holds, and the state changes from $c$ to $c+g_{i,S}(c)\one_i$. Hence $c_i(t)$ is the largest weight that $i$ has received by time $t$, and the reward of the policy is $\sum_ic_i(1)$. The state takes finitely many values, since $c_i(t)\in\{0\}\cup\{w_{i,S}:S\ni i\}$, and the rates $x(t,c)$ are bounded, since $x_{i,S}\le\lambda_S$, and continuous in $t$ by \Cref{lem:lex}. So, by \Cref{obs:rates}, $c(t)$ is a Markov chain that moves from $c$ to $c+g_{i,S}(c)\one_i$ at rate $x_{i,S}(t,c)$, and every offline vertex receives assignments at rate at most $e^t$. Every offline vertex remains available at all times: the demand $e^t$ bounds the rate at which it receives assignments, not their number. This rate grows over time, so early arrivals are spread cautiously, and later the policy uses each vertex more aggressively, since a vertex can still be upgraded.

\begin{algorithm}[ht]
\caption{Free disposal}\label{alg:fd}
\DontPrintSemicolon
\SetArgSty{textup}
\newcommand{\FDcomment}[1]{\textcolor{black!60}{#1}}
\SetCommentSty{FDcomment}
\SetKwComment{Comment}{$\triangleright$\ }{}
\SetKwInput{KwIn}{Input}
\KwIn{offline vertices $[m]$, intensities $\boldsymbol\lambda$, weights $\mathbf w$}
$c_i\gets0$ for all $i\in[m]$\Comment*[r]{weight held at $i$}
\For{each online vertex, of type $S$, arriving at time $t$}{
  $x\gets$ the lexicographic optimal solution of $\OPT^{\mathrm{Exp}}_{g(c)}(e^t\one)$\Comment*[r]{demand $e^t$ at every vertex}
  choose $i\in S$ with probability $x_{i,S}/\lambda_S$, or no vertex with probability $1-\sum_{i\in S}x_{i,S}/\lambda_S$\;
  \If{a vertex $i$ was chosen}{
    assign the arrival to $i$, which discards the online vertex it held; \ $c_i\gets w_{i,S}$\;
  }
}
\end{algorithm}

\begin{theorem}\label{thm:fd-lb}
With free disposal, \Cref{alg:fd} is $(1-e^{1-e})$-competitive.
\end{theorem}

\subsection{Proof of \texorpdfstring{\Cref{thm:fd-lb}}{the theorem}}\label{sec:fd-proof}

First, we begin by defining a potential function $\Psi$ that helps us throughout the proof. For $h\ge0$ and held weights $c$, let $\Phi(h,c)=\E\big[\OPT^{\mathrm{Exp}}_{g(c)}(h\one+\mathbf Z)\big]$ be the expected value of the benchmark with the residual gains when the demand of every offline vertex is shifted by $h$. We track the potential
\begin{equation}\label{eq:Psi}
\Psi(t,c)=\sum_{i\in[m]}c_i+s(t)\,\Phi\big(e^t-1,c\big),\qquad\text{where }\ s(t)=e^{-t}\big(1-\exp(e^t-e)\big).
\end{equation}
The shift $e^t-1=\int_0^te^v\,dv$ is the total demand that the policy allows at every offline vertex up to time $t$. At time $0$, we have $c=0$, $g(0)=\mathbf w$ and $s(0)=1-e^{1-e}$, so \Cref{thm:dfm} gives
\[
\Psi(0,0)=\big(1-e^{1-e}\big)\,\E\big[\OPT^{\mathrm{Exp}}_{\mathbf w}(\mathbf Z)\big]=\big(1-e^{1-e}\big)\,\E\big[\OPT^{\mathrm{Pois}}_{\mathbf w}(\mathbf N)\big].
\]
At time $1$, we have $s(1)=0$, so $\Psi(1,c)=\sum_ic_i$ is the final reward. It therefore suffices to show that $\mathcal L\Psi\ge0$. 

\begin{lemma}\label{lem:upgrade}
For $h\ge0$, held weights $c$ and an offline vertex $i$, let
\[
\Delta_i(h,c)=\Phi(h,c)-\E\big[\OPT^{\mathrm{Exp}}_{g(c)}\big(h\one+\mathbf Z-Z_i\one_i\big)\big]
\]
be the expected marginal value of the random part of the demand of $i$. Then $\Delta_i(h,c)\ge0$, and
\begin{enumerate}[label=(\alph*)]
\item $\Phi(\cdot,c)$ is continuously differentiable on $[0,\infty)$, and $\partial_h\Phi(h,c)=\sum_i\Delta_i(h,c)$;
\item $\Phi(h,c)-\Phi(h,c+\delta\one_i)\le\Delta_i(h,c)+h\delta$ for every $\delta\ge0$.
\end{enumerate}
\end{lemma}

\begin{proof}
By \Cref{lem:tp}(a), $\OPT^{\mathrm{Exp}}_{g(c)}$ is nondecreasing in the demands, so $\Delta_i(h,c)\ge0$. Let $L=\max_{S,\,i\in S}g_{i,S}(c)$.

(a) For $\eta\in\R^m_+$, let $W(\eta)=\E\big[\OPT^{\mathrm{Exp}}_{g(c)}(\eta+\mathbf Z)\big]$, so that $\Phi(h,c)=W(h\one)$. Fix $i$ and $\eta$. For $v\ge0$, let $f(v)$ be the value of $\OPT^{\mathrm{Exp}}_{g(c)}$ when $i$ has demand $v$ and every other vertex $k$ has demand $\eta_k+Z_k$. Then $f$ depends only on $\mathbf Z_{-i}=(Z_k)_{k\neq i}$, and
\[
f(\eta_i+Z_i)=\OPT^{\mathrm{Exp}}_{g(c)}(\eta+\mathbf Z),\qquad f(\eta_i)=\OPT^{\mathrm{Exp}}_{g(c)}\big(\eta+\mathbf Z-Z_i\one_i\big).
\]
For every value of $\mathbf Z_{-i}$, the function $f$ is $L$-Lipschitz and and $0\le f\le L\sum_{S}\lambda_S$ by \Cref{lem:tp}.

Let
\[
F(u)=\E\big[f(u+Z_i)\,\big|\,\mathbf Z_{-i}\big]=\int_0^\infty f(u+v)\,e^{-v}\,dv=e^{u}\int_u^\infty f(v)\,e^{-v}\,dv.
\]
We use two properties of $F$. First, $F$ is $L$-Lipschitz, since for all $u,u'\ge0$,
\[
|F(u)-F(u')|\le\int_0^\infty\big|f(u+v)-f(u'+v)\big|\,e^{-v}\,dv\le L\,|u-u'|.
\]
Second, $F$ is differentiable, with $F'(u)=F(u)-f(u)$, where the derivative at $u=0$ is from the right. Indeed, $f$ is continuous and bounded, so by the fundamental theorem of calculus, the function $u\mapsto\int_u^\infty f(v)e^{-v}\,dv$ is differentiable with derivative $-f(u)e^{-u}$. Then, we get that
\[
F'(u)=e^{u}\int_u^\infty f(v)\,e^{-v}\,dv-e^{u}f(u)\,e^{-u}=F(u)-f(u).
\]

Now let $s\neq0$ with $\eta_i+s\ge0$. By the tower property of expectation, $W(\eta+s\one_i)=\E\big[F(\eta_i+s)\big]$, and in particular $W(\eta)=\E\big[F(\eta_i)\big]$. Hence
\[
\frac{W(\eta+s\one_i)-W(\eta)}{s}=\E\Big[\frac{F(\eta_i+s)-F(\eta_i)}{s}\Big].
\]
For every value of $\mathbf Z_{-i}$, the ratio inside the expectation is at most $L$ in absolute value by the first property, and it converges to $F(\eta_i)-f(\eta_i)$ as $s\to0$ by the second. So, by the dominated convergence theorem, the left side converges as $s\to0$, and
\[
\partial_{\eta_i}W(\eta)=\E\big[F(\eta_i)\big]-\E\big[f(\eta_i)\big]=W(\eta)-\E\big[\OPT^{\mathrm{Exp}}_{g(c)}\big(\eta+\mathbf Z-Z_i\one_i\big)\big],
\]
where the derivative is from the right when $\eta_i=0$. By \Cref{lem:tp}(a), both terms on the right are $L$-Lipschitz in $\eta$ with respect to $\sum_k|\eta_k-\eta'_k|$, so the partial derivatives of $W$ are continuous. Hence $W$ is continuously differentiable, and the chain rule along $\eta=h\one$ gives $\partial_h\Phi(h,c)=\sum_i\partial_{\eta_i}W(h\one)=\sum_i\Delta_i(h,c)$, from the right at $h=0$.

(b) Let $c'=c+\delta\one_i$. Adding and subtracting $\E\big[\OPT^{\mathrm{Exp}}_{g(c)}\big(h\one+\mathbf Z-Z_i\one_i\big)\big]$ and $\E\big[\OPT^{\mathrm{Exp}}_{g(c')}\big(h\one+\mathbf Z-Z_i\one_i\big)\big]$, and using the definition of $\Delta_i(h,c)$, we obtain
\begin{align*}
\Phi(h,c)-\Phi(h,c')\ &=\ \Delta_i(h,c)+\E\big[\OPT^{\mathrm{Exp}}_{g(c)}\big(h\one+\mathbf Z-Z_i\one_i\big)-\OPT^{\mathrm{Exp}}_{g(c')}\big(h\one+\mathbf Z-Z_i\one_i\big)\big]\\
&\quad+\E\big[\OPT^{\mathrm{Exp}}_{g(c')}\big(h\one+\mathbf Z-Z_i\one_i\big)\big]-\Phi(h,c').
\end{align*}
We show that the last difference is nonpositive and that the middle term is at most $h\delta$.

For the last difference, note that the demands $h\one+\mathbf Z-Z_i\one_i$ and $h\one+\mathbf Z$ agree except at $i$, where they equal $h$ and $h+Z_i\ge h$, respectively. Since $\OPT^{\mathrm{Exp}}_{g(c')}$ is nondecreasing in the demands by \Cref{lem:tp}(a), we have $\OPT^{\mathrm{Exp}}_{g(c')}\big(h\one+\mathbf Z-Z_i\one_i\big)\le\OPT^{\mathrm{Exp}}_{g(c')}(h\one+\mathbf Z)$ for every realization of $\mathbf Z$. Taking expectations shows that the last difference is at most $0$.

For the middle term, we first compare the two gain vectors. For every $k\neq i$ we have $c'_k=c_k$, so $g_{k,S}(c')=g_{k,S}(c)$. For every $S\ni i$, since $\delta\ge0$,
\[
g_{i,S}(c')=\max\{w_{i,S}-c_i-\delta,\,0\}\ \ge\ \max\{w_{i,S}-c_i,\,0\}-\delta=g_{i,S}(c)-\delta.
\]
Now fix demands $z\in\R^m_+$ with $z_i=h$, and let $x$ be an optimal solution of $\OPT^{\mathrm{Exp}}_{g(c)}(z)$. The constraints do not depend on the gains, so $x$ is also feasible for $\OPT^{\mathrm{Exp}}_{g(c')}(z)$. Hence
\begin{align*}
\OPT^{\mathrm{Exp}}_{g(c')}(z)\ &\ge\ \sum_{S\subseteq[m]}\sum_{k\in S}g_{k,S}(c')\,x_{k,S}\ \ge\ \sum_{S\subseteq[m]}\sum_{k\in S}g_{k,S}(c)\,x_{k,S}-\delta\sum_{S\ni i}x_{i,S}\\
&\ge\ \OPT^{\mathrm{Exp}}_{g(c)}(z)-h\delta,
\end{align*}
where the second inequality uses $x\ge0$ and the comparison of the gains, and the last one uses the optimality of $x$ and $\sum_{S\ni i}x_{i,S}\le z_i=h$. For every realization of $\mathbf Z$, the demands $h\one+\mathbf Z-Z_i\one_i$ have $i$-th entry $h$. So applying this inequality with $z=h\one+\mathbf Z-Z_i\one_i$ and taking expectations shows that the middle term is at most $h\delta$. Combining the three terms proves~(b).
\end{proof}

\begin{lemma}\label{lem:fd-drift}
For every $t\in[0,1)$ and every state $c$, we have $(\mathcal L\Psi)(t,c)\ge0$.
\end{lemma}

\begin{proof}
Fix $t\in[0,1)$ and a state $c$. If $\Pr[c(t)=c]=0$, then $(\mathcal L\Psi)(t,c)=0$ by convention, proving the claim. Otherwise let $x=x(t,c)$ and write $h=e^t-1$, $s=s(t)$ and $V=\OPT^{\mathrm{Exp}}_{\mathbf g(c)}(e^t\one)$. We also write $\Phi$, $\Delta_i$ and $\partial_h\Phi$ for their values at $(h,c)$. By \Cref{lem:upgrade}(a), $\Psi$ is continuously differentiable in $t$, and the rates are continuous in $t$, so \Cref{lem:generator} gives
\[
(\mathcal L\Psi)(t,c)=\partial_t\Psi(t,c)+\sum_S\sum_{i\in S}x_{i,S}\Big(\Psi\big(t,c+g_{i,S}(c)\one_i\big)-\Psi(t,c)\Big).
\]
Fix a pair $(i,S)$. Moving from $c$ to $c+g_{i,S}(c)\one_i$ raises $\sum_kc_k$ by $g_{i,S}(c)$, and, by \Cref{lem:upgrade}(b) with $\delta=g_{i,S}(c)$, it lowers $\Phi$ by at most $\Delta_i+h\,g_{i,S}(c)$. Since $s\ge0$,
\[
\Psi\big(t,c+g_{i,S}(c)\one_i\big)-\Psi(t,c)\ \ge\ (1-hs)\,g_{i,S}(c)-s\,\Delta_i .
\]
Since $x$ is an optimal solution of $\OPT^{\mathrm{Exp}}_{g(c)}(e^t\one)$, we have $\sum_S\sum_{i\in S}x_{i,S}\,g_{i,S}(c)=V$. Since $x$ is feasible, $\sum_{S\ni i}x_{i,S}\le e^t$ for every $i$, and since $\Delta_i\ge0$, \Cref{lem:upgrade}(a) gives $\sum_S\sum_{i\in S}x_{i,S}\,\Delta_i=\sum_i\big(\sum_{S\ni i}x_{i,S}\big)\Delta_i\le e^t\,\partial_h\Phi$. Thus, we get
\[
\sum_S\sum_{i\in S}x_{i,S}\Big(\Psi\big(t,c+g_{i,S}(c)\one_i\big)-\Psi(t,c)\Big)\ \ge\ (1-hs)\,V-s\,e^t\,\partial_h\Phi .
\]
By the chain rule, $\partial_t\Psi(t,c)=s'(t)\,\Phi+s\,e^t\,\partial_h\Phi$. Adding the two, the terms with $\partial_h\Phi$ cancel, and
\[
(\mathcal L\Psi)(t,c)\ \ge\ (1-hs)\,V+s'(t)\,\Phi .
\]

It remains to compute $s'(t)$ and to compare $V$ with $\Phi$. Writing $s(t)=e^{-t}-\exp(e^t-e-t)$ and differentiating, we get
\[
s'(t)=-e^{-t}-(e^t-1)\exp(e^t-e-t).
\]
By the definition of $s$, we have $\exp(e^t-e-t)=e^{-t}-s$, and $e^t-1=h$. Substituting both,
\[
s'(t)=-e^{-t}-h\big(e^{-t}-s\big)=-(1+h)\,e^{-t}+hs=hs-1,
\]
where the last step uses $(1+h)\,e^{-t}=e^te^{-t}=1$. Thus, we get
\[
(\mathcal L\Psi)(t,c)\ \ge\ (1-hs)\,V+(hs-1)\,\Phi\ =\ (1-hs)\,(V-\Phi).
\]
We show that both factors on the right are nonnegative.

For the first factor, since $t\le1$, we have $e^t-e\le0$, so $0<\exp(e^t-e)\le1$, and hence $0\le s\le e^{-t}$. Since $h\ge0$, this gives
\[
hs\ \le\ (e^t-1)\,e^{-t}\ =\ 1-e^{-t},\qquad\text{so}\qquad 1-hs\ \ge\ e^{-t}\ >\ 0.
\]
For the second factor, $\OPT^{\mathrm{Exp}}_{g(c)}$ is concave in the demands by \Cref{lem:tp}(a). Since every entry of $\mathbf Z$ has mean $1$, the demands $h\one+\mathbf Z$ have mean $(1+h)\one=e^t\one$. So Jensen's inequality gives
\[
\Phi\ =\ \E\big[\OPT^{\mathrm{Exp}}_{g(c)}(h\one+\mathbf Z)\big]\ \le\ \OPT^{\mathrm{Exp}}_{g(c)}\big(\E[h\one+\mathbf Z]\big)\ =\ \OPT^{\mathrm{Exp}}_{g(c)}(e^t\one)\ =\ V.
\]
This is the step that uses the demand $e^t$ of the policy: it equals the mean demand $1+h$ of every offline vertex in the residual benchmark. Hence $(\mathcal L\Psi)(t,c)\ge(1-hs)(V-\Phi)\ge0$.

\end{proof}

\begin{proof}[Proof of \Cref{thm:fd-lb}]
By \Cref{lem:upgrade}(a), $\Psi$ is continuously differentiable in $t$. The held weights take finitely many values, and the rates are bounded and continuous in $t$. So Dynkin's formula (\Cref{fact:dynkin}) and \Cref{lem:fd-drift} give
\[
\E\big[\Psi(1,c(1))\big]-\Psi(0,0)=\E\Big[\int_0^1(\mathcal L\Psi)(t,c(t))\,dt\Big]\ \ge\ 0 .
\]
Since $s(1)=0$, we have $\E\big[\Psi(1,c(1))\big]=\E\big[\sum_ic_i(1)\big]=\ALG$. Together with $\Psi(0,0)=(1-e^{1-e})\,\E\big[\OPT^{\mathrm{Pois}}_{\mathbf w}(\mathbf N)\big]$, this proves the theorem.
\end{proof}

\begin{remark}[Where $e^t$ and $s(t)$ come from]\label{rem:fd-choice}
Suppose that the policy uses the demand $\beta(t)$ at every offline vertex, and that the potential uses the shift $h(t)=\int_0^t\beta(v)\,dv$ in place of $e^t-1$ and a multiplier $s\ge0$. The proof of \Cref{lem:fd-drift} then gives $(\mathcal L\Psi)(t,c)\ge(1-hs)\,\OPT^{\mathrm{Exp}}_{g(c)}(\beta(t)\one)+s'\,\Phi(h,c)$. By Jensen's inequality, $\Phi(h,c)\le\OPT^{\mathrm{Exp}}_{g(c)}((1+h)\one)$, which is at most $\OPT^{\mathrm{Exp}}_{g(c)}(\beta(t)\one)$ if $\beta\ge1+h$. Under this constraint, the drift is nonnegative if $s'=hs-1$ and $hs\le1$, and the solution with $s(1)=0$ has $s(0)=\int_0^1\exp\big(-\int_0^th(v)\,dv\big)\,dt$. This is largest when $h$ is smallest, that is, when $h'=\beta=1+h$. Hence $h(t)=e^t-1$, $\beta(t)=e^t$, $s$ is as in~\eqref{eq:Psi}, and $s(0)=\int_0^1e^{1+t-e^t}\,dt=1-e^{1-e}$.
\end{remark}

%% file: no-disposal-lower.tex
\section{Without Disposal}\label{sec:irr}

    In this section, we give an online policy that is $0.7002$-competitive without disposal. Without disposal, an assignment uses up an offline vertex for good: a vertex that is matched early can no longer accept a heavier online vertex that arrives later. So a policy must not match the offline vertices too quickly.

\subsection{The Policy}\label{sec:irr-policy}

    Our policy routes each arrival by the lexicographic optimal solution of the offline scheduling benchmark, with the weights as gains, with demand $0$ at every matched offline vertex, and with the same demand $\beta(t)$ at every free offline vertex at time $t$. We call $\beta$ the \emph{cap}, since it caps the rate at which a free vertex is matched.
    
    The state of our policy at time $t\in[0,1]$ consists of the set $A(t)\subseteq[m]$ of free offline vertices and the weights earned at the offline vertices so far, that is, the state $X(t)$ of \Cref{sec:policies}. Initially, $A(0)=[m]$ and no weight is earned. Unlike with free disposal, the gains do not depend on the state: they are always the weights $\mathbf w$. The policy uses the state only through the free set $A$, which determines the demands $\beta(t)\one_A$; the earned weights only record the reward. 
    
    When an online vertex arrives at time $t$ with free set $A$, \Cref{alg:irr} applies the routing rule of \Cref{def:routing} with the gains $\mathbf w$ and the demands $\beta(t)\one_A$, that is, with the rates $x(t,A)=x^{\mathbf w}(\beta(t)\one_A)$. A matched vertex has demand $0$, so $\sum_{S\ni i}x_{i,S}=0$ for every $i\notin A$, and a vertex $i$ that is chosen for an online vertex of type $S$ is always free. So the arrival is matched to $i$, the policy earns $w_{i,S}$, and $i$ leaves the free set. Hence the reward of the policy is the total weight earned by time $1$.
    
    The state takes finitely many values, the demands $\beta(t)\one_A$ are bounded and piecewise continuous in $t$, since the cap jumps only once, and so the rates $x(t,A)$ are bounded and piecewise continuous in $t$ by \Cref{lem:lex}. So, by \Cref{obs:rates}, the state is a Markov chain, and every free offline vertex is matched at rate at most $\beta(t)$. The cap thus controls how fast the free vertices are used up. It is small at the beginning, so early arrivals are spread cautiously and every offline vertex keeps a good chance of remaining free for a later and possibly heavier online vertex. After a switch time $T$, the cap grows exponentially, as in the free disposal setting, and the policy uses the remaining free vertices more aggressively.

\begin{algorithm}[ht]
\caption{Without disposal}\label{alg:irr}
\DontPrintSemicolon
\SetArgSty{textup}
\newcommand{\IRRcomment}[1]{\textcolor{black!60}{#1}}
\SetCommentSty{IRRcomment}
\SetKwComment{Comment}{$\triangleright$\ }{}
\SetKwInput{KwIn}{Input}
\KwIn{offline vertices $[m]$, intensities $\boldsymbol\lambda$, weights $\mathbf w$; the cap $\beta$ of \Cref{def:cap}}
$A\gets[m]$\Comment*[r]{free vertices}
\For{each online vertex, of type $S$, arriving at time $t$}{
  $x\gets$ the lexicographic optimal solution of $\OPT^{\mathrm{Exp}}_{\mathbf w}(\beta(t)\one_A)$\Comment*[r]{demand $0$ once matched}
  choose $i\in S$ with probability $x_{i,S}/\lambda_S$, or no vertex with probability $1-\sum_{i\in S}x_{i,S}/\lambda_S$\;
  \If{a vertex $i$ was chosen}{
    match the arrival to $i$; \ $A\gets A\setminus\{i\}$\;
  }
}
\end{algorithm}

    We now define the cap $\beta(t)$ used by the policy.

\begin{definition}\label{def:cap}
Let $\Gamma=0.7002$, $T=1-\Gamma$, $b=(1-\log T)\,e^{-\Gamma}$, and $k=2(b-1)/T^2$. The cap is
\[
\beta(t)=\begin{cases}kt, & 0\le t<T,\\ b\,e^{t-T}, & T\le t\le1.\end{cases}
\]
\end{definition}

We call $[0,T)$ the first phase and $[T,1]$ the second phase. Let $h(t)=\int_0^t\beta(v)\,dv$. Then $h(t)=(b-1)t^2/T^2$ for $t\le T$, and $h(t)=be^{t-T}-1$ for $t\ge T$. So $\beta=1+h$ in the second phase, and $e^{-h(1)}=T$ by the choice of $b$.

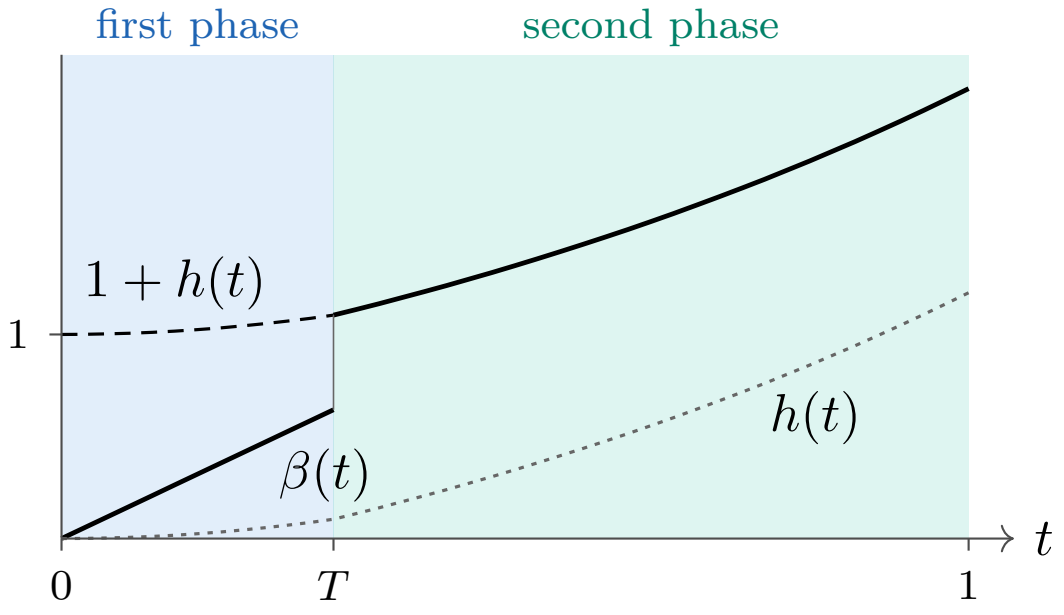
\begin{figure}[ht]
\centering
\begin{tikzpicture}[font=\small,
  tick/.style={black!70,line width=0.4pt},
  curve/.style={black,line width=0.9pt,line join=round}]
  \fill[phaseI,opacity=0.13] (0,0) rectangle (1.799,3.2);
  \fill[phaseIII,opacity=0.13] (1.799,0) rectangle (6,3.2);
  \node[phaseI!80!black,font=\scriptsize] at (0.900,3.38) {first phase};
  \node[phaseIII!70!black,font=\scriptsize] at (3.900,3.38) {second phase};
  \draw[curve] plot coordinates {(0.000,0.000) (0.150,0.071) (0.300,0.142) (0.450,0.213) (0.600,0.284) (0.749,0.355) (0.899,0.426) (1.049,0.497) (1.199,0.568) (1.349,0.639) (1.499,0.710) (1.649,0.781) (1.799,0.852)};
  \draw[curve] plot coordinates {(1.799,1.478) (1.949,1.515) (2.099,1.553) (2.249,1.593) (2.399,1.633) (2.549,1.674) (2.699,1.717) (2.849,1.760) (2.999,1.805) (3.149,1.851) (3.299,1.898) (3.449,1.946) (3.599,1.995) (3.749,2.045) (3.899,2.097) (4.049,2.150) (4.199,2.205) (4.350,2.261) (4.500,2.318) (4.650,2.376) (4.800,2.437) (4.950,2.498) (5.100,2.562) (5.250,2.626) (5.400,2.693) (5.550,2.761) (5.700,2.831) (5.850,2.903) (6.000,2.976)};
  \draw[black,line width=0.6pt,dash pattern=on 3pt off 2pt] plot coordinates {(0.000,1.350) (0.150,1.351) (0.300,1.354) (0.450,1.358) (0.600,1.364) (0.749,1.372) (0.899,1.382) (1.049,1.393) (1.199,1.407) (1.349,1.422) (1.499,1.439) (1.649,1.457) (1.799,1.478)};
  \draw[black!60,line width=0.6pt,dash pattern=on 1pt off 1.5pt] plot coordinates {(0.000,0.000) (0.150,0.001) (0.300,0.004) (0.450,0.008) (0.600,0.014) (0.749,0.022) (0.899,0.032) (1.049,0.043) (1.199,0.057) (1.349,0.072) (1.499,0.089) (1.649,0.107) (1.799,0.128) (1.949,0.165) (2.099,0.203) (2.249,0.243) (2.399,0.283) (2.549,0.324) (2.699,0.367) (2.849,0.410) (2.999,0.455) (3.149,0.501) (3.299,0.548) (3.449,0.596) (3.599,0.645) (3.749,0.695) (3.899,0.747) (4.049,0.800) (4.199,0.855) (4.350,0.911) (4.500,0.968) (4.650,1.026) (4.800,1.087) (4.950,1.148) (5.100,1.212) (5.250,1.276) (5.400,1.343) (5.550,1.411) (5.700,1.481) (5.850,1.553) (6.000,1.626)};
  \draw[black!60,line width=0.3pt] (1.799,0.852) -- (1.799,1.478);
  \node[anchor=west] at (1.30,0.42) {$\beta(t)$};
  \node[anchor=south] at (0.75,1.38) {$1+h(t)$};
  \node[anchor=west] at (4.55,0.80) {$h(t)$};
  \draw[->,tick] (0,0) -- (6.3,0) node[right,black] {$t$};
  \draw[tick] (0,0) -- (0,3.2);
  \foreach \x/\l in {0/0,1.799/T,6/1} \draw[tick] (\x,0) -- (\x,-0.08) node[below,black,font=\scriptsize] {$\l$};
  \draw[tick] (0,1.35) -- (-0.08,1.35) node[left,black,font=\scriptsize] {$1$};
\end{tikzpicture}
\caption{The cap $\beta(t)$ (solid), $1+h(t)$ (dashed) and $h(t)$ (dotted).}
\label{fig:cap}
\end{figure}

    Next, we provide a set of inequalities that we use in our analysis.
\begin{lemma}\label{lem:irr-numerics}
    The following inequalities hold:
\begin{enumerate}[label=(\alph*)]
    \item $0<2(b-1)<T$.
    \item $1.09<b<1.095$, $k>2$ and $kT<0.64$.
    \item $\int_0^1e^{-h(v)}\,dv>\Gamma$.
\end{enumerate}
\end{lemma}

    Next, we provide the main theorem of this section.
\begin{theorem}\label{thm:irr-lb}
    Without disposal, \Cref{alg:irr} is $\Gamma$-competitive for $\Gamma=0.7002$, i.e., on every instance,
    $$\ALG\ \ge\ 0.7002\cdot\E\big[\OPT^{\mathrm{Pois}}_{\mathbf w}(\mathbf N)\big].$$
\end{theorem}

\subsection{Proof of \texorpdfstring{\Cref{thm:irr-lb}}{the theorem}}\label{sec:irr-proof}
    
    We prove \Cref{thm:irr-lb} in four steps. In Step~1, we express $\ALG$ as the integral over time of the benchmark evaluated at the demands $\beta(t)\one_{A(t)}$ used by the policy, where $A(t)$ is the set of free offline vertices at time $t$. The events $\{i\in A(t)\}$ for different offline vertices $i$ are dependent, so we couple $A(t)$ with a random set $B(t)\subseteq A(t)$ that contains every offline vertex independently with probability $e^{-h(t)}$. In Step~2, we pick the time $\tau$ uniformly at random and replace the deterministic demand vector $\beta(\tau)\one_{B(\tau)}$ by a random demand vector $\mathbf Y$ that lies coordinatewise below the exponential demands $\mathbf Z$ of \Cref{sec:scheduling} and satisfies $\E[\mathbf Y\mid\tau,B(\tau)]=\beta(\tau)\one_{B(\tau)}$; by concavity, this replacement can only lower the value. 
    In Step~3, we reduce the comparison of the benchmark at $\mathbf Y$ and at $\mathbf Z$ to the inequality $\E[\min\{Y_1,a\}]\ge\Gamma\,\E[\min\{Z_1,a\}]$ for a single vertex and all $a\ge0$, and in Step~4, we prove this inequality. Together, the four steps give
    \begin{align*}
    \ALG\ &\ge\ \int_0^1\E\big[\OPT^{\mathrm{Exp}}_{\mathbf w}\big(\beta(t)\one_{B(t)}\big)\big]\,dt\ \ge\ \E\big[\OPT^{\mathrm{Exp}}_{\mathbf w}(\mathbf Y)\big]\\
    &\ge\ \Gamma\,\E\big[\OPT^{\mathrm{Exp}}_{\mathbf w}(\mathbf Z)\big]=\Gamma\,\E\big[\OPT^{\mathrm{Pois}}_{\mathbf w}(\mathbf N)\big],
    \end{align*}
    where the inequalities follow from Step~1, Step~2, and Steps~3 and~4, respectively, and the equality is \Cref{thm:dfm}. Only Steps~2 and~4 use the shape of the cap.

    \paragraph{Step 1: an independent subset of the free set.} The state of \Cref{alg:irr} consists of the free set $A$ and the weights earned at the offline vertices. The demands $\beta(t)\one_A$ are bounded and piecewise continuous in $t$, since the cap jumps only at $T$. So \Cref{obs:rates} applies with the rates $x(t,A)=x^{\mathbf w}(\beta(t)\one_A)$. In particular, a free vertex $i$ is matched at rate $\sum_{S\ni i}x_{i,S}(t,A)\le\beta(t)$, which depends only on $t$ and $A$, so the free set $A(t)$ is a Markov chain. Let $\phi(X)$ be the total weight earned in state $X$, that is, the sum of the weights earned at the offline vertices. Then $\phi(X(0))=0$ and $\E[\phi(X(1))]=\ALG$.

    Fix $t\in[0,1)\setminus\{T\}$, so that the rates are continuous at $t$. Since the chain has finitely many states, the realized state $X(t)$ almost surely has positive probability, that is, $\Prob[X(t)=X]>0$ for $X=X(t)$. Moreover, $\phi$ does not depend on $t$, an assignment of an online vertex of type $S$ to a free vertex $i$ increases $\phi$ by $w_{i,S}$, and $x_{i,S}(t,A)=0$ for every matched vertex $i\notin A$, since its demand is $0$. So \Cref{lem:generator} and the optimality of $x$ give, almost surely,
    \[
    (\mathcal L\phi)\big(t,X(t)\big)=\sum_S\sum_{i\in S}w_{i,S}\,x_{i,S}\big(t,A(t)\big)=\OPT^{\mathrm{Exp}}_{\mathbf w}\big(\beta(t)\one_{A(t)}\big).
    \]
    Both sides are bounded, so integrating over $t$ with Fubini's theorem and applying Dynkin's formula (\Cref{fact:dynkin}) gives
    \begin{equation}\label{eq:alg}
        \ALG=\E\Big[\int_0^1\OPT^{\mathrm{Exp}}_{\mathbf w}\big(\beta(t)\one_{A(t)}\big)\,dt\Big].
    \end{equation}
        
    The difficulty in using~\eqref{eq:alg} is that the free set $A(t)$ depends on the history of the policy, so the entries of $\one_{A(t)}$ are correlated in a complicated way. The cap gives a marginal bound: a free vertex is matched at rate at most $\beta(t)$, so $\Pr[i\in A(t)]\ge e^{-h(t)}$ for every $i$. However, $\OPT^{\mathrm{Exp}}_{\mathbf w}$ is not linear, and marginal probabilities alone say nothing about $\E\big[\OPT^{\mathrm{Exp}}_{\mathbf w}(\beta(t)\one_{A(t)})\big]$. Instead, we couple $A(t)$ with a set $B(t)$ that contains every vertex independently with probability $e^{-h(t)}$ and satisfies $B(t)\subseteq A(t)$ for every outcome. This product structure is what lets us identify $B(t)$ with the set $\{i:Z_i>h(t)\}$ in Step~2, and then apply \Cref{lem:reduction}.

\begin{lemma}\label{lem:shadow}
    There are random sets $B(t)\subseteq A(t)$ such that, for every $t$, $B(t)$ contains each offline vertex independently with probability $e^{-h(t)}$. Hence
    \[
    \ALG\ \ge\ \int_0^1\E\big[\OPT^{\mathrm{Exp}}_{\mathbf w}\big(\beta(t)\one_{B(t)}\big)\big]\,dt .
    \]
\end{lemma}

\begin{proof}
Write $r_i(t,A)=\sum_{S\ni i}x_{i,S}(t,A)$ for the rate at which \Cref{alg:irr} matches a free vertex $i$ when the free set is $A$; by \Cref{obs:rates}, $r_i(t,A)\le\beta(t)$. We construct $A(t)$ and $B(t)$ on a common probability space as follows.
\begin{enumerate}
  \item \emph{Clocks.} Every offline vertex $i$ gets a Poisson process of intensity $\beta(t)$ on $[0,1]$, its \emph{clock}. The clocks of different vertices are independent.
  \item \emph{Initial state.} $A(0)=B(0)=[m]$.
  \item \emph{Updates.} The sets change only at ticks. When the clock of $i$ ticks at time $t$:
  \begin{itemize}
    \item $i$ is removed from $B$ (if still there);
    \item if $i\in A(t^-)$, then $i$ is removed from $A$ with probability $r_i(t,A(t^-))/\beta(t)$, using fresh random bits; otherwise $A$ is unchanged.
  \end{itemize}
\end{enumerate}

    Next, we show that $A$ has the same distribution of the free set. A vertex $i\in A$ leaves $A$ at rate $\beta(t)\cdot r_i(t,A)/\beta(t)=r_i(t,A)$. So $A$ is a Markov chain with the same initial state and the same rates as the free set of \Cref{alg:irr}, and hence has the same distribution.

    Now we show that $B(t)\subseteq A(t)$. Every removal of $i$ from $A$ happens at a tick of the clock of $i$, and that tick also removes $i$ from $B$. So $B(t)\subseteq A(t)$ for every $t$ and every outcome.

    The set $B(t)$ consists of the vertices whose clocks have not ticked in $[0,t]$. Since the clocks are independent, each vertex lies in $B(t)$ independently with probability $e^{-\int_0^t\beta(t) dt}=e^{-h(t)}$.

Finally, $\beta(t)\one_{B(t)}\le\beta(t)\one_{A(t)}$ for every $t$ and every outcome, so~\eqref{eq:alg} and the monotonicity of $\OPT^{\mathrm{Exp}}_{\mathbf w}$ (\Cref{lem:tp}(a)) give $\ALG\ge\E\Big[\int_0^1\OPT^{\mathrm{Exp}}_{\mathbf w}(\beta(t)\one_{B(t)})\,dt\Big]$. The integrand is nonnegative and jointly measurable, since $B(t)$ is right-continuous with finitely many values, so Tonelli's theorem exchanges the expectation and the integral.
\end{proof}

\paragraph{Step 2: a random demand.}
    At time $t$, \Cref{alg:irr} gives every free vertex the same deterministic demand $\beta(t)$, while the benchmark $\E\big[\OPT^{\mathrm{Exp}}_{\mathbf w}(\mathbf Z)\big]$ of \Cref{thm:dfm} uses random exponential demands. To compare the two, we replace the deterministic demand $\beta(t)\one_{B(t)}$ of \Cref{lem:shadow} by a random demand $\mathbf Y$ with the same conditional mean, built on the same probability space as $\mathbf Z$ and satisfying $\mathbf Y\le\mathbf Z$ coordinatewise. Since $\OPT^{\mathrm{Exp}}_{\mathbf w}$ is concave, this replacement can only lower the value, so the lower bound on $\ALG$ survives. The gain is that $\mathbf Y$ lies below $\mathbf Z$, so in Step~3 the comparison of $\E\big[\OPT^{\mathrm{Exp}}_{\mathbf w}(\mathbf Y)\big]$ with $\E\big[\OPT^{\mathrm{Exp}}_{\mathbf w}(\mathbf Z)\big]$ reduces to an inequality for a single vertex. To obtain a single random vector rather than one for every time $t$, we also pick the time $t=\tau$ uniformly at random.

    Let $\mathbf Z=(Z_i)_{i\in[m]}$ be the exponential demands of \Cref{sec:scheduling}, with independent coordinates $Z_i\sim\mathrm{Exp}(1)$, and let $\tau$ be uniform on $[0,1]$ and independent of $\mathbf Z$. 
    
    Let $\widetilde B=\{i:Z_i>h(\tau)\}$. For every $t_0\in[0,1]$, the set $\{i:Z_i>h(t_0)\}$ contains each vertex independently with probability $\Pr[Z_i>h(t_0)]=e^{-h(t_0)}$, so it has the same distribution as $B(t_0)$ in \Cref{lem:shadow}. Since $\tau$ is independent of $\mathbf Z$, it follows that
    \[
    \ALG\ \ge\ \int_0^1\E\big[\OPT^{\mathrm{Exp}}_{\mathbf w}\big(\beta(t_0)\one_{\{i:Z_i>h(t_0)\}}\big)\big]\,dt_0=\E\big[\OPT^{\mathrm{Exp}}_{\mathbf w}\big(\beta(\tau)\one_{\widetilde B}\big)\big].
    \]
    
    Next, we introduce the random demand $\mathbf Y$ satisfying the mentioned properties. Let
    $$Y_i=\one\{Z_i>h(\tau)\}\,\min\{Z_i,\ell(\tau)\},$$
    where $\ell:[0,1]\to[0,\infty]$ is a function with $\ell\ge h$, to be chosen below. So $Y_i=0$ outside $\widetilde B$, and on $\widetilde B$ it equals $Z_i$ truncated at level $\ell(\tau)$; in particular, $0\le\mathbf Y\le\mathbf Z$.
    
    We choose $\ell$ so that $Y_i$ has mean $\beta(\tau)$ on $\widetilde B$. Given $\tau$ and $Z_i>h(\tau)$, the excess $Z_i-h(\tau)$ is a unit exponential by memorylessness, and $Y_i=h(\tau)+\min\{Z_i-h(\tau),\ \ell(\tau)-h(\tau)\}$. Moreover, for $X\sim\mathrm{Exp}(1)$ and $c\in[0,\infty]$:
    \[
    \E[\min\{X,c\}]=\int_0^\infty\Pr\big[\min\{X,c\}>u\big]\,du=\int_0^c e^{-u}\,du=1-e^{-c}.
    \]
     So, with $c=\ell(\tau)-h(\tau)\geq 0$,
    \[
    \E\big[Y_i\,\big|\,\tau,\,Z_i>h(\tau)\big]=h(\tau)+1-e^{h(\tau)-\ell(\tau)},
    \]
    which equals $\beta(\tau)$ if we set
    $$\ell(t)=h(t)-\log\big(1+h(t)-\beta(t)\big),$$
    with $\log0=-\infty$. This choice is valid: in the first phase, $\beta-h=(b-1)t(2-t)/T^2\ge0$ and $\beta<2(b-1)/T<1$ by \Cref{lem:irr-numerics}(a); in the second phase, $\beta=1+h$. So $0\le1+h-\beta\le1$ and $\ell\ge h$, with $\ell=\infty$ in the second phase, where no truncation occurs.
    Since $Y_i$ is a function of $\tau$ and $Z_i$ alone, given $\tau$ and $\widetilde B$ the $Y_i$ are independent, vanish outside $\widetilde B$, and have mean $\beta(\tau)$ on $\widetilde B$. Thus $\E[\mathbf Y\mid\tau,\widetilde B]=\beta(\tau)\one_{\widetilde B}$.
    
    By \Cref{lem:tp}(a),  $\OPT^{\mathrm{Exp}}_{\mathbf w}$ is concave, so
\[
\E\big[\OPT^{\mathrm{Exp}}_{\mathbf w}(\mathbf Y)\,\big|\,\tau,\widetilde B\big]\ \le\ \OPT^{\mathrm{Exp}}_{\mathbf w}\big(\E[\mathbf Y\mid\tau,\widetilde B]\big)=\OPT^{\mathrm{Exp}}_{\mathbf w}\big(\beta(\tau)\one_{\widetilde B}\big).
\]
Taking expectations and combining with the bound above gives
\begin{equation}\label{eq:irr-Y}
\ALG\ \ge\ \E\big[\OPT^{\mathrm{Exp}}_{\mathbf w}\big(\beta(\tau)\one_{\widetilde B}\big)\big]\ \ge\ \E\big[\OPT^{\mathrm{Exp}}_{\mathbf w}(\mathbf Y)\big].
\end{equation}
Jensen's inequality uses only the conditional mean of $\mathbf Y$. The facts that $\mathbf Y\le\mathbf Z$ and that each pair $(Y_i,Z_i)$ is a function of $(\tau,Z_i)$ are used in Step~3.

\paragraph{Step 3: reduction to one vertex.}
    It remains to compare $\E\big[\OPT^{\mathrm{Exp}}_{\mathbf w}(\mathbf Y)\big]$ with $\E\big[\OPT^{\mathrm{Exp}}_{\mathbf w}(\mathbf Z)\big]$. Both depend on all $m$ coordinates at once, so we reveal the demands one vertex at a time and write $\OPT^{\mathrm{Exp}}_{\mathbf w}(\mathbf Z)$ as a sum of marginal values $f_i(Z_i)$, where $f_i$ is the marginal value of the demand of vertex $i$ on top of $Z_1,\dots,Z_{i-1}$. Since $\mathbf Y\le\mathbf Z$, submodularity shows that the same functions give a lower bound $\sum_i f_i(Y_i)$ on $\OPT^{\mathrm{Exp}}_{\mathbf w}(\mathbf Y)$. Each $f_i$ is concave and piecewise linear, hence a nonnegative combination of truncations $v\mapsto\min\{v,a\}$, so it suffices to compare $\E[\min\{Y_i,a\}]$ with $\E[\min\{Z_i,a\}]$ for every $a\ge0$. This is an inequality for a single vertex, which we prove in Step~4. We define $f_i$ through $Z_1,\dots,Z_{i-1}$ rather than $Y_1,\dots,Y_{i-1}$ because the coordinates of $\mathbf Y$ are dependent through $\tau$, while the pair $(Y_i,Z_i)$ is independent of $Z_1,\dots,Z_{i-1}$.

\begin{lemma}\label{lem:reduction}
Let $\mathbf Y$ be a random vector with $0\le\mathbf Y\le\mathbf Z$ such that, for every $i$, the pair $(Y_i,Z_i)$ is independent of $(Z_j)_{j<i}$ and satisfies $\E[\min\{Y_i,a\}]\ge\Gamma\,\E[\min\{Z_i,a\}]$ for every $a\ge0$. Then $\E\big[\OPT^{\mathrm{Exp}}_{\mathbf w}(\mathbf Y)\big]\ge\Gamma\,\E\big[\OPT^{\mathrm{Exp}}_{\mathbf w}(\mathbf Z)\big]$.
\end{lemma}

\begin{proof}
    Write $\OPT=\OPT^{\mathrm{Exp}}_{\mathbf w}$, and note that $\OPT(\mathbf 0)=0$. For every $i$ and $v\ge0$, let
    \[
    f_i(v)=\OPT(Z_1,\dots,Z_{i-1},v,0,\dots,0)-\OPT(Z_1,\dots,Z_{i-1},0,\dots,0),
    \]
    a random function determined by $Z_1,\dots,Z_{i-1}$. The value $f_i(Z_i)$ is the change of $\OPT$ when the $i$-th coordinate is revealed, so the sum telescopes: $\sum_{i=1}^m f_i(Z_i)=\OPT(\mathbf Z)$.

    Next, we show that the same functions bound $\OPT(\mathbf Y)$ from below. Fix $i$, and let $u=(Y_1,\dots,Y_i,0,\dots,0)$ and $u'=(Z_1,\dots,Z_{i-1},0,\dots,0)$. Since $\mathbf Y\le\mathbf Z$, we have 
    $$u\vee u'=(Z_1,\dots,Z_{i-1},Y_i,0,\dots,0) \text{ and } u\wedge u'=(Y_1,\dots,Y_{i-1},0,\dots,0).$$
    So \Cref{lem:submod}, in the form $\OPT(u)-\OPT(u\wedge u')\ge\OPT(u\vee u')-\OPT(u')$, gives
    \[
    \OPT(Y_1,\dots,Y_i,0,\dots,0)-\OPT(Y_1,\dots,Y_{i-1},0,\dots,0)\ \ge\ f_i(Y_i).
    \]
    The left sides telescope as $i$ runs from $1$ to $m$, so $\OPT(\mathbf Y)\ge\sum_{i=1}^m f_i(Y_i)$.

    We now write $f_i$ as a combination of truncations. Fix a realization of $Z_1,\dots,Z_{i-1}$, so that $f_i$ is a deterministic function of $v$. By \Cref{lem:tp}, $f_i$ is nondecreasing, concave and bounded, with $f_i(0)=0$, and by \Cref{lem:submod} it is the minimum of finitely many affine functions of $v$. So $f_i$ is piecewise linear, with breakpoints $0=a_0<a_1<\dots<a_K$ and slopes $\sigma_1\ge\dots\ge\sigma_K\ge\sigma_{K+1}=0$ on the successive pieces, which depend on $Z_1,\dots,Z_{i-1}$.
    The last slope vanishes because $f_i$ is bounded.
    Then
    $$ f_i(v)=\sum_{k=1}^K(\sigma_k-\sigma_{k+1})\min\{v,a_k\}\qquad(v\ge0),$$
    since both sides vanish at $0$ and have slope $\sum_{j\ge k}(\sigma_j-\sigma_{j+1})=\sigma_k$ on $(a_{k-1},a_k)$.

    Condition on $Z_1,\dots,Z_{i-1}$. Then $f_i$ is a fixed function, so its breakpoints $a_k$ and coefficients $\sigma_k-\sigma_{k+1}\ge0$ are fixed numbers, and the pair $(Y_i,Z_i)$ keeps its distribution, since it is independent of $(Z_j)_{j<i}$. So the assumption $\E[\min\{Y_i,a\}]\ge\Gamma\,\E[\min\{Z_i,a\}]$ holds conditionally for every $a\ge0$. Applying it with $a=a_k$, multiplying by $\sigma_k-\sigma_{k+1}\geq 0$ and summing over $k$ gives
    \[
    \E\big[f_i(Y_i)\,\big|\,Z_1,\dots,Z_{i-1}\big]\ \ge\ \Gamma\,\E\big[f_i(Z_i)\,\big|\,Z_1,\dots,Z_{i-1}\big].
    \]
    
    Taking expectations and summing over $i$,
    \[
    \E\big[\OPT(\mathbf Y)\big]\ \ge\ \sum_{i=1}^m\E\big[f_i(Y_i)\big]\ \ge\ \Gamma\sum_{i=1}^m\E\big[f_i(Z_i)\big]=\Gamma\,\E\big[\OPT(\mathbf Z)\big].
    \qedhere
    \]
\end{proof}
The vector $\mathbf Y$ of Step~2 satisfies $0\le\mathbf Y\le\mathbf Z$, and each pair $(Y_i,Z_i)$ is a function of $(\tau,Z_i)$, so it is independent of $(Z_j)_{j<i}$ and has the same distribution as $(Y_1,Z_1)$. The remaining assumption of \Cref{lem:reduction}, the inequality for a single vertex, is proved in Step~4.

\paragraph{Step 4: the inequality for one vertex.}
    It remains to prove the single-vertex inequality assumed in \Cref{lem:reduction}: $\E[\min\{Y_1,a\}]\ge\Gamma\,\E[\min\{Z_1,a\}]$ for every $a\ge0$. The two sides agree at $a=0$, and as we show $\E[Y_1]=\Gamma=\Gamma\,\E[Z_1]$, they also agree as $a\to\infty$. 
    Writing both sides of the inequality through their tails, the inequality therefore follows once the tail $\Prob(Y_1>u)$ lies above $\Gamma e^{-u}$ for small $u$ and below it for large $u$, that is, once the two tails cross only once. Intuitively, the truncation in Step~2 removes the large values of $Z_1$ and keeps the small ones, so $Y_1$ has relatively more mass at small values than $\Gamma Z_1$. To prove the single crossing, we measure the threshold $u$ on the uniform scale $x=\Prob(Z_1\le u)=1-e^{-u}$. A positive value of $Y_1$ can fall below the threshold in two ways: either $Z_1$ is already small, or Step~2 clips it. Write $F(x)=\Prob(0<Y_1\le u)$. We show that $F(x)/x$ is increasing while the first phase can contribute. The two events enter this calculation through their contributions to $xF'(x)-F(x)$: the first contributes at least $x^2/2$, and the second contributes at least $-x^2/k$. Their sum is positive because $k>2$.

\begin{lemma}\label{lem:one-vertex}
$\E[\min\{Y_1,a\}]\ge\Gamma\,\E[\min\{Z_1,a\}]$ for every $a\ge0$.
\end{lemma}

\begin{proof}
    We first compute the mean of $Y_1$ and the probability that it is positive. By Step~2, $Y_1$ is positive exactly when $Z_1>h(\tau)$, which has probability $e^{-h(\tau)}$ given $\tau$, and then it has conditional mean $\beta(\tau)$. So
    \[
    \E[Y_1]=\int_0^1\beta(v)e^{-h(v)}\,dv= \int_0^1 d(-e^{-h(v)}) =\Big[-e^{-h(v)}\Big]_0^1=1-e^{-h(1)}=1-T=\Gamma=\Gamma\,\E[Z_1],
    \]
    where we used $h'=\beta$ on each phase, $h(0)=0$, and $e^{-h(1)}=T$ by the choice of $b$ in \Cref{def:cap}. Moreover, $p:=\Prob(Y_1>0)=\int_0^1e^{-h(v)}\,dv>\Gamma$ by \Cref{lem:irr-numerics}(c). By the tail formula $\E[\min\{X,a\}]=\int_0^a\Prob(X>u)\,du$ for nonnegative $X$, so the difference of the two sides is
    \[
    D(a)=\E[\min\{Y_1,a\}]-\Gamma\,\E[\min\{Z_1,a\}]=\int_0^a\big(\Prob(Y_1>u)-\Gamma e^{-u}\big)\,du .
    \]
    It vanishes at $a=0$ and tends to $\E[Y_1]-\Gamma=0$ as $a\to\infty$.

    Next, we show that it suffices to prove that the integrand $g(u)=\Prob(Y_1>u)-\Gamma e^{-u}$ changes sign at most once, from nonnegative to nonpositive, say at $u^*$. Indeed, then $D(a)=\int_0^ag\ge0$ for $a\le u^*$, and $D(a)=-\int_a^\infty g\ge0$ for $a>u^*$, since $\int_0^\infty g=0$.

    We now change the scale. Let $x=1-e^{-u}\in[0,1)$, and write $X(t)=1-e^{-h(t)}$ and $C(t)=1-e^{-\ell(t)}$, with $C=1$ in the second phase, where $\ell=\infty$. Let $F(x)=\Prob(0<Y_1\le u)$. Then $\Prob(Y_1>u)=p-F(x)$ and $\Gamma e^{-u}=\Gamma(1-x)$, so for $x>0$,
    \[
    \frac{g(u)}{x}=\frac{p-\Gamma}{x}+\Gamma-\frac{F(x)}{x}.
    \]
    The first term is positive and strictly decreasing in $x$. Let $c=\lim_{t\to T^-}C(t)$. We show below that $g\le0$ for $x\ge c$, and that $F(x)/x$ is increasing on $(0,c)$. Then $g(u)/x$ is strictly decreasing on $(0,c)$, so $g$ changes sign at most once there, from positive to negative, and it stays nonpositive for $x\ge c$. Since $u\mapsto x$ is increasing, this is the desired single crossing.

    Next, we describe $C$ in the first phase. There $\beta=kt$ and $h=kt^2/2$, where $k=2(b-1)/T^2$, so with $s=e^{-h}$,
    \[
    C(t)=1-(1+h-kt)s=1-(1+h)s+kts,\qquad C'(t)=ks\big(1-(2-t)h\big).
    \]
    By \Cref{lem:irr-numerics}(b), $h\le h(T)=b-1<0.1$ in the first phase, so $C'>0$. Thus $C$ increases from $C(0)=0$ to $c$ on $[0,T)$. Moreover, $(1+h)s\le1$ gives $C(t)\ge kts$, and $1-c=(b-kT)e^{1-b}>(1.09-0.64)e^{-0.1}>0.4$, so $c<0.6$, again by \Cref{lem:irr-numerics}(b).

    If $x\ge c$, then for every $v<T$ we have $C(v)<c\le x$, that is, $\ell(v)<u$, so $Y_1\le\ell(\tau)<u$ whenever $\tau<T$. Hence $Y_1>u$ requires $\tau\ge T$, which has probability $1-T=\Gamma$, and $Z_1>u$, which has probability $e^{-u}$ independently of $\tau$. So $\Prob(Y_1>u)\le\Gamma e^{-u}$, that is, $g(u)\le0$.

    Now let $0<x<c$, and let $t=t(x)\in(0,T)$ satisfy $C(t)=x$. Given $\tau=v$, we have $0<Y_1\le u$ exactly in one of two disjoint cases: either $h(v)<Z_1\le u$, or $Z_1>u$ and $\ell(v)\le u$; in the second case $Z_1>h(v)$ holds automatically, since $\ell\ge h$. The first case has probability $(e^{-h(v)}-e^{-u})^+=(x-X(v))^+$. The second has probability $(1-x)$ if $C(v)\le x$, that is, if $v\le t$, and $0$ otherwise. Integrating over $v$,
    \[
    F(x)=\int_0^1\big(x-X(v)\big)^+\,dv+(1-x)\,t(x).
    \]
    Since $C'>0$, the function $t(x)$ is differentiable, and differentiation gives
    \[
    x^2\Big(\frac{F(x)}x\Big)'=xF'(x)-F(x)=\int_{\{v:X(v)<x\}}X(v)\,dv-\Big(t-(1-x)\,x\,t'(x)\Big).
    \]
    We bound the two terms. For the first term, $X$ is increasing with $X(0)=0$ and $X(1)=\Gamma>x$, and $0\le X'=\beta e^{-h}\le(1+h)e^{-h}\le1$, since $\beta\le1+h$ by Step~2. So
    \[
    \int_{\{v:X(v)<x\}}X(v)\,dv\ \ge\ \int_{\{v:X(v)<x\}}X(v)X'(v)\,dv=\frac{x^2}2 .
    \]
    For the second term, the formulas for $C$ and $C'$ give
    \[
    x\,t'(x)=\frac{C(t)}{C'(t)}\ \ge\ \frac{t}{1-(2-t)h}\ \ge\ t\big(1+(2-t)h\big).
    \]
    Since $x<0.6$ and $t<0.3$, we have $(1-x)(2-t)\ge x$. Hence
    \[
    t-(1-x)\,x\,t'(x)\ \le\ t\big(x-(1-x)(2-t)h\big)\ \le\ tx(1-h)\ \le\ txs\ \le\ \frac{x^2}k,
    \]
    where the last step uses $x=C(t)\ge kts$. Combining the two bounds, $x^2(F(x)/x)'\ge x^2(1/2-1/k)>0$, since $k>2$ by \Cref{lem:irr-numerics}(b). So $F(x)/x$ is increasing on $(0,c)$, which completes the proof.
\end{proof}

\begin{proof}[Proof of \Cref{thm:irr-lb}]
    We check that the vector $\mathbf Y$ of Step~2 satisfies the assumptions of \Cref{lem:reduction}. First, $0\le\mathbf Y\le\mathbf Z$. Second, each pair $(Y_i,Z_i)$ is the same function of $(\tau,Z_i)$, and $(\tau,Z_i)$ is independent of $(Z_j)_{j<i}$, since $\tau$ is independent of $\mathbf Z$ and the coordinates of $\mathbf Z$ are independent. So $(Y_i,Z_i)$ is independent of $(Z_j)_{j<i}$ and has the same distribution as $(Y_1,Z_1)$. Third, by \Cref{lem:one-vertex} and this equality of distributions, $\E[\min\{Y_i,a\}]\ge\Gamma\,\E[\min\{Z_i,a\}]$ for every $i$ and every $a\ge0$. Hence,
    \[
    \ALG\ \overset{\eqref{eq:irr-Y}}{\ge}\ \E\big[\OPT^{\mathrm{Exp}}_{\mathbf w}(\mathbf Y)\big]\ \overset{\text{\Cref{lem:reduction}}}{\ge}\ \Gamma\,\E\big[\OPT^{\mathrm{Exp}}_{\mathbf w}(\mathbf Z)\big]\ \overset{\text{\Cref{thm:dfm}}}{=}\ \Gamma\,\E\big[\OPT^{\mathrm{Pois}}_{\mathbf w}(\mathbf N)\big].
    \qedhere
    \]
\end{proof}

\begin{remark}[The role of the cap]\label{rem:irr-cap}
    Only Steps~2 and~4 depend on the choice of the cap. Steps~1 and~3 hold for every bounded, piecewise continuous cap $\beta\ge0$: identity~\eqref{eq:alg} and \Cref{lem:shadow}, with $h(t)=\int_0^t\beta$, use only that $\beta$ bounds the rate at which a free vertex is matched, and \Cref{lem:reduction} does not involve $\beta$ at all.

    Step~2 requires
    \[
    h(t)\ \le\ \beta(t)\ \le\ 1+h(t)\qquad\text{for all }t\in[0,1],
    \]
    which is exactly what makes the truncation level $\ell=h-\log(1+h-\beta)$ well defined with $\ell\ge h$. The upper bound cannot be avoided in this construction: on the event $Z_i>h(t)$, the demand $Z_i$ has conditional mean $1+h(t)$, so no truncation of $Z_i$ can have conditional mean larger than $1+h(t)$. Our cap satisfies $\beta\ge h$ and $\beta<1$ in the first phase, and $\beta=1+h$ in the second phase, which is the largest cap that Step~2 allows.

        In Step~4, the cap determines the ratio itself: $\Gamma=\E\,Y_1=1-e^{-h(1)}$, so a faster-growing cap raises the target. On the other hand, our proof of \Cref{lem:one-vertex} uses $\Prob(Y_1>0)=\int_0^1e^{-h(v)}\,dv\ge\Gamma$, which holds for our cap by \Cref{lem:irr-numerics}(c) and favors a slowly growing cap. The two-phase cap balances these two requirements.
\end{remark}

%% file: no-disposal-upper.tex
\section{An Upper Bound Without Disposal}\label{sec:irr-ub}

In this section, we give an upper bound on the competitive ratio of any online policy in the without disposal setting. We show that no online policy does much better than our policy in \Cref{sec:irr}.

\begin{theorem}\label{thm:irr-ub}
There is an instance on which every online policy without disposal satisfies
\[
\ALG\ <\ 0.70147\cdot\E\big[\OPT^{\mathrm{Pois}}_{\mathbf w}(\mathbf N)\big].
\]
In particular, no online policy without disposal is $0.70147$-competitive.
\end{theorem}

Together with \Cref{thm:irr-lb}, the optimal competitive ratio without disposal lies between $0.7002$ and $0.70147$.

\paragraph{The instance.} Fix $m\ge3$ and $\varepsilon\in(0,1)$, and let
\[
\alpha_1=\log2-\tfrac12,\quad\alpha_2=\tfrac23,\quad\alpha_3=\tfrac16,\qquad\omega_1=1.23,\quad\omega_2=1.06,\quad\omega_3=1 .
\]
There are four kinds of online vertices, and all edges of an online vertex have the same weight, i.e., the instance is vertex weighted.
\begin{itemize}
\item Private offers: for every $i\in[m]$, online vertices of type $\{i\}$ arrive at intensity $\varepsilon$, with weight $1/\varepsilon$.
\item Class $1$: for every $i\in[m]$, online vertices of type $\{i\}$ arrive at intensity $\alpha_1$, with weight $\omega_1$.
\item Class $2$: for every set $S\subseteq[m]$ of three offline vertices, online vertices of type $S$ arrive at intensity $m\alpha_2/\binom m3$, with weight $\omega_2$.
\item Class $3$: online vertices of type $[m]$ arrive at intensity $m\alpha_3$, with weight $\omega_3$.
\end{itemize}
Thus the online vertices of class $k$ arrive at total intensity $m\alpha_k$. Let $A\subseteq[m]$ with $|A|=am$, and let $k=m-am$. Some types of different kinds have the same neighborhood but different weights; as explained in the footnote of \Cref{sec:contributions}, this is allowed.

\begin{lemma}\label{lem:ub-triples}
Let $A\subseteq[m]$ with $|A|=am$. Then the online vertices of class $2$ with a neighbor in $A$ arrive at total intensity between $m\alpha_2\big(1-(1-a)^3\big)$ and $m\alpha_2\big(1-(1-a)^3\big)+3\alpha_2$.
\end{lemma}

\paragraph{The offline benchmark.} First, we give a lower bound on $\E\big[\OPT^{\mathrm{Pois}}_{\mathbf w}(\mathbf N)\big]$. We use the following lemma from \cite{DFM26}.\footnote{For a complete proof of the lemma, refer to Appendix D.1 of \cite{DFM26}.}

\begin{lemma}[{\cite[Lemma~3.2]{DFM26}}]\label{lem:ub-deficiency}
Let $g_{i,S}=1$ for every type $S$ and every $i\in S$. Then, for every $z\in\R^m_+$,
\[
\OPT^{\mathrm{Exp}}_{g}(z)=z([m])-\max_{A\subseteq[m]}\big(z(A)-\Lambda(A)\big).
\]
\end{lemma}

For $k\in\{1,2,3\}$, let $\nu_k$ be the maximum cardinality of a matching between $[m]$ and the online vertices of classes $1,\dots,k$.

\begin{lemma}\label{lem:ub-prefix}
$\E[\nu_1]=(1-\sqrt e/2)\,m$, $\ \E[\nu_2]\ge\frac56m-2\sqrt m\ $ and $\ \E[\nu_3]\ge m-2\sqrt m$.
\end{lemma}

\begin{proof}
The online vertices of class $1$ adjacent to $i$ arrive at intensity $\alpha_1$, so $\nu_1$ is the number of offline vertices that receive at least one of them, and $\E[\nu_1]=m(1-e^{-\alpha_1})=m(1-\sqrt e/2)$.

Let $k\in\{2,3\}$, and consider the instance that consists of the classes $1,\dots,k$, with unit weights. Its maximum matching has size $\nu_k$, and we write $\Lambda_k(A)$ for its value of $\Lambda(A)$ for any $A \subseteq [m]$. By \Cref{thm:dfm}, \Cref{lem:ub-deficiency} and $\E[\mathbf Z([m])]=m$,
\[
\E[\nu_k]=m-\E\Big[\max_{A\subseteq[m]}\big(\mathbf Z(A)-\Lambda_k(A)\big)\Big].
\]
The empty set gives $\mathbf Z(\varnothing)-\Lambda_k(\varnothing)=0$. Let $A$ be nonempty, with $|A|=am$, so that $0<a\le1$.

The types of class $1$ that meet $A$ are the sets $\{i\}$ with $i\in A$, of total intensity $\alpha_1am$. The types of class $2$ that meet $A$ have a total intensity of at least $m\alpha_2\big(1-(1-a)^3\big)$ by \Cref{lem:ub-triples}. The type $[m]$ of class $3$ meets $A$ and has intensity $m\alpha_3$. Hence
\[
\Lambda_2(A)\ \ge\ m\,\ell(a),\qquad\Lambda_3(A)\ \ge\ m\big(\ell(a)+\alpha_3\big),\qquad\text{where }\ \ell(a)=\alpha_1a+\alpha_2\big(1-(1-a)^3\big).
\]

Since $Z_i=\int_0^\infty\one\{Z_i>v\}\,dv$ for every $i$, and since at most $\min\{am,|\{i:Z_i>v\}|\}$ vertices $i\in A$ satisfy $Z_i>v$,
\[
\mathbf Z(A)\ =\ \int_0^\infty|\{i\in A:Z_i>v\}|\,dv\ \le\ \int_0^\infty\min\big\{am,\,|\{i:Z_i>v\}|\big\}\,dv .
\]
For all $x,y\ge0$, $\min\{am,x\}\le\min\{am,y\}+|x-y|$. We apply this with $x=|\{i:Z_i>v\}|$ and $y=me^{-v}$. Since $me^{-v}\ge am$ exactly when $v\le\log(1/a)$,
\[
\int_0^\infty\min\{am,me^{-v}\}\,dv\ =\ am\log\frac1a+\int_{\log(1/a)}^\infty me^{-v}\,dv\ =\ m\,a(1-\log a).
\]
Hence
\[
\mathbf Z(A)\ \le\ m\,a(1-\log a)+mD,\qquad\text{where }\ D=\frac1m\int_0^\infty\big|\,|\{i:Z_i>v\}|-me^{-v}\big|\,dv
\]
does not depend on $A$. For every $v\ge0$, the demands exceed $v$ independently with probability $e^{-v}$, so $|\{i:Z_i>v\}|$ is binomial with parameters $m$ and $e^{-v}$. Its mean is $me^{-v}$ and its variance is $me^{-v}(1-e^{-v})\le me^{-v}$. By the Cauchy--Schwarz inequality $\E[|Y|]\le\sqrt{\E[Y^2]}$, applied to $Y=|\{i:Z_i>v\}|-me^{-v}$, we get $\E[|Y|]\le\sqrt m\,e^{-v/2}$. Therefore, we get $\E[D]\le\frac1{\sqrt m}\int_0^\infty e^{-v/2}\,dv=\frac2{\sqrt m}$.

Let $f(a)=a(1-\log a)-\ell(a)$ for $a\in(0,1]$. Since $\alpha_1=\log2-\frac12$ and $\alpha_2=\frac23$,
\[
f'(a)=\tfrac12-\log(2a)-2(1-a)^2,\qquad f''(a)=-\frac1a+4(1-a)=-\frac{(1-2a)^2}a\ \le\ 0 .
\]
So $f$ is concave, and since $f'(\frac12)=0$, every $a\in(0,1]$ satisfies $f(a)\le f(\frac12)+f'(\frac12)(a-\frac12)=f(\frac12)$, where
\[
f\big(\tfrac12\big)=\tfrac12+\tfrac12\log2-\tfrac12\big(\log2-\tfrac12\big)-\tfrac23\cdot\tfrac78=\tfrac16 .
\]
Combining the three bounds and using $\alpha_3=\frac16$, every nonempty $A$ satisfies
\[
\mathbf Z(A)-\Lambda_2(A)\ \le\ mf(a)+mD\ \le\ \frac m6+mD,\qquad\mathbf Z(A)-\Lambda_3(A)\ \le\ mf(a)+mD-m\alpha_3\ \le\ mD .
\]
Since $D\ge0$, the same bounds hold for the empty set. Hence $\max_A\big(\mathbf Z(A)-\Lambda_2(A)\big)\le\frac m6+mD$ and $\max_A\big(\mathbf Z(A)-\Lambda_3(A)\big)\le mD$. Taking expectations in the formula for $\E[\nu_k]$ and using $\E[D]\le2/\sqrt m$ gives $\E[\nu_2]\ge\frac56m-2\sqrt m$ and $\E[\nu_3]\ge m-2\sqrt m$.
\end{proof}

\begin{lemma}\label{lem:ub-opt}
$\E\big[\OPT^{\mathrm{Pois}}_{\mathbf w}(\mathbf N)\big]\ \ge\ (\omega_1-\omega_2)\,\E[\nu_1]+(\omega_2-\omega_3)\,\E[\nu_2]+\omega_3\,\E[\nu_3]+m\big(1-e^{-\varepsilon}\big)\big(1/\varepsilon-\omega_1\big)$.
\end{lemma}

\begin{proof}
Start with a maximum-cardinality matching between $[m]$ and the online vertices of class $1$. Extend it along augmenting paths\footnote{An augmenting path for a matching $M$ is a path whose two end vertices are not matched by $M$ and whose edges alternate between edges outside $M$ and edges of $M$. Exchanging these edges, which we call augmenting along the path, gives a matching with one more edge, and a matching has maximum cardinality exactly when no augmenting path exists.} to a maximum-cardinality matching that may also use class $2$, and then to one that may also use class $3$. Augmenting along a path keeps every matched vertex matched. So the final matching $M$ matches at least $\nu_k$ online vertices of classes $1,\dots,k$, and at most $\nu_k$, since these edges form a matching. Hence $M$ matches exactly $\nu_k-\nu_{k-1}$ online vertices of class $k$, where $\nu_0=0$, and its weight is
\[
\sum_{k=1}^3\omega_k(\nu_k-\nu_{k-1})=(\omega_1-\omega_2)\nu_1+(\omega_2-\omega_3)\nu_2+\omega_3\nu_3 .
\]
Finally, at every offline vertex that receives a private offer, match one private offer instead, and drop the edge of $M$ at this vertex if there is one. This gains $1/\varepsilon$ and loses at most $\omega_1$, and every offline vertex receives a private offer with probability $1-e^{-\varepsilon}$. Taking expectations proves the lemma.
\end{proof}

\paragraph{Online policies.} Next, we give an upper bound on $\ALG$. By the symmetry of the instance defined, it does not change if we relabel the offline vertices. So, for each kind, the total intensity of the online vertices that still have a free neighbor depends only on how many offline vertices are matched, and not on which ones. Suppose that a fraction $\theta<1$ of the offline vertices is matched. The private offers at the free vertices arrive at total intensity $\varepsilon m(1-\theta)$ and have weight $1/\varepsilon$, so they are worth $m(1-\theta)$ per unit of time. The online vertices of class $k$ with a free neighbor arrive at total intensity at most $m\rho_k(\theta)$, plus $3\alpha_2$ if $k=2$,\footnote{See \Cref{lem:ub-triples} for the case $k=2$.} where
\[
\rho_1(\theta)=\alpha_1(1-\theta),\qquad\rho_2(\theta)=\alpha_2(1-\theta^3),\qquad\rho_3(\theta)=\alpha_3 .
\]

To bound the reward, we view the offline vertices as goods and the online vertices of the three classes as buyers. We fix a function $p:[0,1]\to[0,\infty)$, the price, which we choose below. If an online vertex of class $k$ is matched at a time when a fraction $\theta$ of the offline vertices is already matched, we say that it buys a good at price $p(\theta)$, and we call $\omega_k-p(\theta)$ its surplus. So the weight of every such match is the sum of its price and its surplus, and the reward of a policy is the sum of three parts: the total price, the total surplus, and the total weight of the matched private offers. We bound them as follows.
\begin{itemize}
\item Every match raises the number of matched offline vertices by one, so different goods are sold at different values $\theta\in\{0,1/m,\dots,(m-1)/m\}$. Since $p\ge0$, the total price is at most $\sum_{j=0}^{m-1}p(j/m)$.
\item The surplus of a buyer of class $k$ is at most $(\omega_k-p(\theta))^+$, and only buyers with a free neighbor can be matched. Given the history up to a time at which a fraction $\theta<1$ of the offline vertices is matched, these buyers arrive at total intensity at most $m\rho_k(\theta)$, plus $3\alpha_2$ if $k=2$. Since $p\ge0$, the expected surplus collected per unit of time is therefore at most $m\sum_{k=1}^3\rho_k(\theta)(\omega_k-p(\theta))^++3\alpha_2\omega_2$.
\item The private offers at the free vertices arrive at total intensity $\varepsilon m(1-\theta)$ and have weight $1/\varepsilon$, so the expected weight of the matched private offers per unit of time is at most $m(1-\theta)$.
\end{itemize}
The matched offline vertices no longer receive private offers, which would be worth $m\theta$ per unit of time. We require that the expected surplus per unit of time does not exceed this loss, up to the additive term $3\alpha_2\omega_2$, that is, that $p=p(\theta)$ satisfies
\begin{equation}\label{eq:ub-price}
\sum_{k=1}^3\rho_k(\theta)\,(\omega_k-p)^+\ \le\ \theta
\end{equation}
for every $\theta\in[0,1]$. Then the surplus and the private offers together are worth at most $m+3\alpha_2\omega_2$ per unit of time, and hence at most $m+3\alpha_2\omega_2$ over $[0,1]$, so every policy earns at most $m+\sum_{j=0}^{m-1}p(j/m)+3\alpha_2\omega_2$. \Cref{lem:ub-online} below proves this formally. In this sense, $p(\theta)$ bounds what a match made while a fraction $\theta$ is matched adds to the value $m$ of waiting for the private offers. A higher price satisfies~\eqref{eq:ub-price} more easily but gives a weaker bound, so we take the least one.

For $\theta\in[0,1]$, let $p(\theta)$ be the least $p\ge0$ that satisfies~\eqref{eq:ub-price}.

\begin{lemma}\label{lem:ub-price}
For every $\theta\in[0,1]$, the price $p(\theta)$ is well defined. Moreover, $p$ is nonincreasing on $[0,1]$, and $p(0)=\omega_1$.
\end{lemma}

\begin{lemma}\label{lem:ub-price-formula}
For every $\theta\in[0,1)$,
\[
p(\theta)=\max\big\{0,P_1(\theta),P_2(\theta),P_3(\theta)\big\},\qquad\text{where}\quad P_k(\theta)=\frac{\sum_{h\le k}\rho_h(\theta)\,\omega_h-\theta}{\sum_{h\le k}\rho_h(\theta)} .
\]
\end{lemma}

\begin{lemma}\label{lem:ub-integral}
Let $x_1=\alpha_1(\omega_1-\omega_2)/\big(1+\alpha_1(\omega_1-\omega_2)\big)$, and let $x_2,x_3\in(0,1)$ be the solutions of
\[
\rho_1(\theta)(\omega_1-\omega_3)+\rho_2(\theta)(\omega_2-\omega_3)=\theta\qquad\text{and}\qquad\sum_{k=1}^3\rho_k(\theta)\,\omega_k=\theta ,
\]
respectively. Then $0<x_1<x_2<x_3<1$, the price $p$ equals $P_k$ on $[x_{k-1},x_k]$ for $k\in\{1,2,3\}$, where $x_0=0$, and $p$ equals $0$ on $[x_3,1]$. In particular,
\[
\int_0^1p(\theta)\,d\theta\ =\ \omega_1x_1+\frac{x_1+\log(1-x_1)}{\alpha_1}+\int_{x_1}^{x_2}P_2(\theta)\,d\theta+\int_{x_2}^{x_3}P_3(\theta)\,d\theta .
\]
\end{lemma}

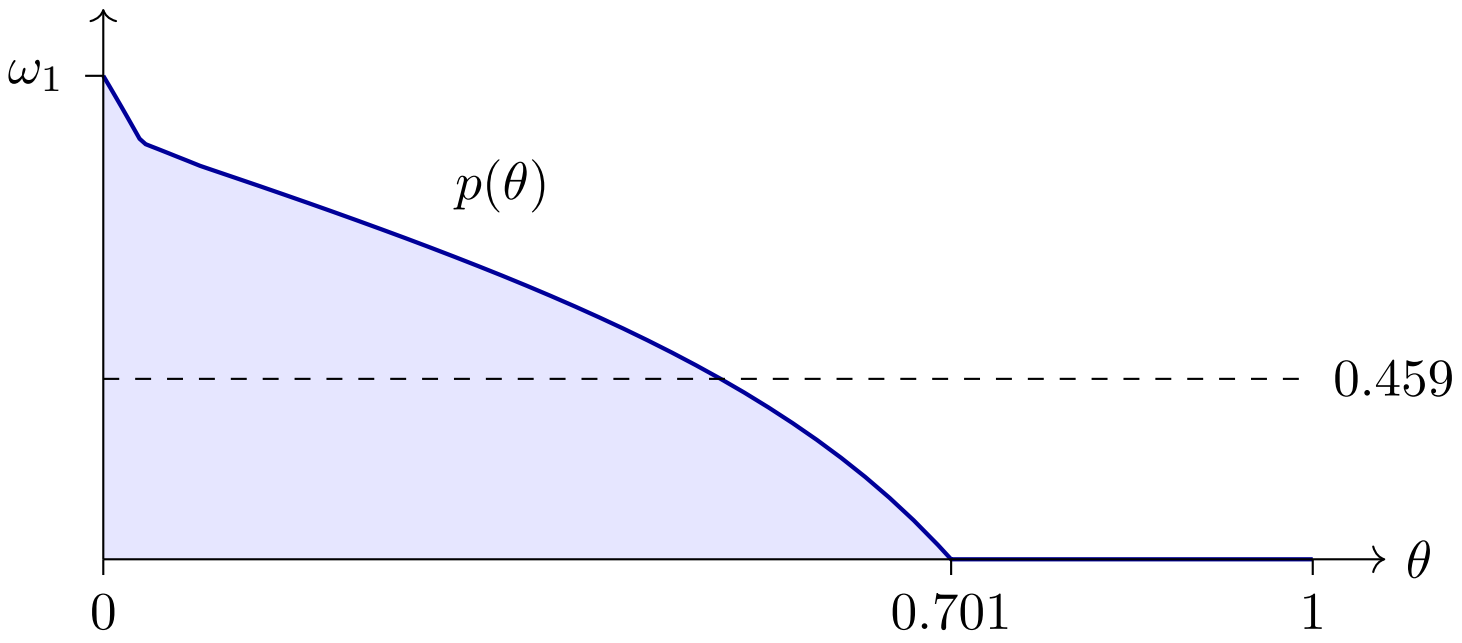
\begin{figure}[ht]
\centering
\begin{tikzpicture}[x=8cm,y=2.6cm,font=\small]
\fill[blue!10] (0,0) -- plot coordinates {(0.0000,1.2300) (0.0050,1.2040) (0.0100,1.1777) (0.0150,1.1512) (0.0200,1.1243) (0.0250,1.0972) (0.0300,1.0699) (0.0350,1.0561) (0.0400,1.0500) (0.0450,1.0440) (0.0500,1.0379) (0.0550,1.0318) (0.0600,1.0256) (0.0650,1.0195) (0.0700,1.0134) (0.0750,1.0072) (0.0800,1.0010) (0.0900,0.9905) (0.1100,0.9696) (0.1300,0.9486) (0.1500,0.9273) (0.1700,0.9058) (0.1900,0.8840) (0.2100,0.8619) (0.2300,0.8395) (0.2500,0.8168) (0.2700,0.7936) (0.2900,0.7700) (0.3100,0.7459) (0.3300,0.7213) (0.3500,0.6960) (0.3700,0.6700) (0.3900,0.6432) (0.4100,0.6155) (0.4300,0.5869) (0.4500,0.5571) (0.4700,0.5261) (0.4900,0.4937) (0.5100,0.4598) (0.5300,0.4241) (0.5500,0.3863) (0.5700,0.3463) (0.5900,0.3038) (0.6100,0.2583) (0.6300,0.2094) (0.6500,0.1566) (0.6700,0.0993) (0.6900,0.0368) (0.7010,0.0000)} -- cycle;
\draw[thick,blue!60!black] plot coordinates {(0.0000,1.2300) (0.0050,1.2040) (0.0100,1.1777) (0.0150,1.1512) (0.0200,1.1243) (0.0250,1.0972) (0.0300,1.0699) (0.0350,1.0561) (0.0400,1.0500) (0.0450,1.0440) (0.0500,1.0379) (0.0550,1.0318) (0.0600,1.0256) (0.0650,1.0195) (0.0700,1.0134) (0.0750,1.0072) (0.0800,1.0010) (0.0900,0.9905) (0.1100,0.9696) (0.1300,0.9486) (0.1500,0.9273) (0.1700,0.9058) (0.1900,0.8840) (0.2100,0.8619) (0.2300,0.8395) (0.2500,0.8168) (0.2700,0.7936) (0.2900,0.7700) (0.3100,0.7459) (0.3300,0.7213) (0.3500,0.6960) (0.3700,0.6700) (0.3900,0.6432) (0.4100,0.6155) (0.4300,0.5869) (0.4500,0.5571) (0.4700,0.5261) (0.4900,0.4937) (0.5100,0.4598) (0.5300,0.4241) (0.5500,0.3863) (0.5700,0.3463) (0.5900,0.3038) (0.6100,0.2583) (0.6300,0.2094) (0.6500,0.1566) (0.6700,0.0993) (0.6900,0.0368) (0.7010,0.0000)} -- (1,0);
\draw[dashed] (0,0.459) -- (1,0.459) node[right] {$0.459$};
\draw[->] (0,0) -- (1.06,0) node[right] {$\theta$};
\draw[->] (0,0) -- (0,1.4);
\foreach \x/\l in {0/0,0.701/0.701,1/1} \draw (\x,0) -- (\x,-0.04) node[below] {$\l$};
\draw (0,1.23) -- (-0.015,1.23) node[left] {$\omega_1$};
\node at (0.33,0.95) {$p(\theta)$};
\end{tikzpicture}
\caption{The price $p(\theta)$ and its average over $[0,1]$ (dashed).}\label{fig:ub-price}
\end{figure}

\Cref{fig:ub-price} shows the price. It decreases from $p(0)=\omega_1$, vanishes from $\theta\approx0.701$ on, and its average over $[0,1]$ is about $0.459$.

\begin{lemma}\label{lem:pasta}
For $t\in[0,1]$, let $M(t)$ be the set of offline vertices that are matched before time $t$, and let $Q(t)=g(M(t))$ for a function $g\ge0$ on the subsets of $[m]$. Then, for every type $S$, the expected sum of $Q$ over the arrival times of type $S$ in $[0,1]$ equals $\lambda_S\,\E[\int_0^1Q(t)\,dt]$.
\end{lemma}

\begin{lemma}\label{lem:ub-online}
Every online policy without disposal satisfies $\ALG\le m+\sum_{j=0}^{m-1}p(j/m)+3\alpha_2\omega_2$.
\end{lemma}

\begin{proof}
Fix a policy. Let $M(t)$ be the set of offline vertices that are matched before time $t$, and let $\theta(t)=|M(t)|/m$. For every type $S$, let $\mathcal T_S$ be the set of its arrival times in $[0,1]$. For every $i\in[m]$, let $\mathcal P_i$ be the set of arrival times of the private offers at $i$ in $[0,1]$. For $k\in\{1,2,3\}$, let $\mathcal S_k$ be the set of types of class $k$.

If an online vertex of class $k$ is matched at time $t$, we split its weight $\omega_k$ into its price $p(\theta(t))$ and its surplus $\omega_k-p(\theta(t))$. Let $P$ be the total price, let $U$ be the total surplus, and let $V$ be the total weight of the matched private offers. Then $\ALG=\E[P]+\E[U]+\E[V]$, and we bound the three terms separately.

\emph{Prices.} Every match increases $|M(t)|$ by one, so different matches occur at different values of $|M(t)|\in\{0,1,\dots,m-1\}$. Since $p\ge0$, it follows that $P\le\sum_{j=0}^{m-1}p(j/m)$.

\emph{Surpluses.} Let $S\in\mathcal S_k$. Let $Q_S(t)=(\omega_k-p(\theta(t)))^+$ if $S\not\subseteq M(t)$, and $Q_S(t)=0$ otherwise, and let $U_S$ be the total surplus of the matched online vertices of type $S$. If an online vertex of type $S$ arrives at time $T$ and is matched, it is matched to a vertex of $S$ that is not in $M(T)$. So $S\not\subseteq M(T)$, and its surplus is $\omega_k-p(\theta(T))\le Q_S(T)$. Since $Q_S\ge0$, it follows that $U_S\le\sum_{T\in\mathcal T_S}Q_S(T)$. Since $Q_S(t)$ is a function of $M(t)$, \Cref{lem:pasta} gives
\[
\E[U_S]\ \le\ \E\Big[\sum_{T\in\mathcal T_S}Q_S(T)\Big]\ =\ \lambda_S\,\E\Big[\int_0^1Q_S(t)\,dt\Big].
\]
Summing over the finitely many types of the three classes, we get
\[
\E[U]\ \le\ \E\Big[\int_0^1\sum_{k=1}^3\sum_{S\in\mathcal S_k}\lambda_SQ_S(t)\,dt\Big].
\]
Now fix $t\in[0,1]$ and $k\in\{1,2,3\}$. For every $S\in\mathcal S_k$, the value $Q_S(t)$ is $(\omega_k-p(\theta(t)))^+$ if $S\not\subseteq M(t)$, and $0$ otherwise. So
\[
\sum_{S\in\mathcal S_k}\lambda_SQ_S(t)\ =\ \big(\omega_k-p(\theta(t))\big)^+\sum_{S\in\mathcal S_k:\ S\not\subseteq M(t)}\lambda_S .
\]
The last sum is the total intensity of the types of class $k$ that contain a vertex outside $M(t)$:
\begin{itemize}
\item for $k=1$, it equals $\alpha_1(m-|M(t)|)=m\rho_1(\theta(t))$;
\item for $k=2$, it is at most $m\rho_2(\theta(t))+3\alpha_2$, by \Cref{lem:ub-triples} applied to $A=[m]\setminus M(t)$;
\item for $k=3$, it is at most $m\alpha_3=m\rho_3(\theta(t))$.
\end{itemize}
Moreover, $(\omega_2-p(\theta(t)))^+\le\omega_2$, since $p\ge0$. Hence, using~\eqref{eq:ub-price} at $\theta=\theta(t)$ in the last step,
\[
\sum_{k=1}^3\sum_{S\in\mathcal S_k}\lambda_SQ_S(t)\ \le\ m\sum_{k=1}^3\rho_k(\theta(t))\big(\omega_k-p(\theta(t))\big)^++3\alpha_2\omega_2\ \le\ m\,\theta(t)+3\alpha_2\omega_2 .
\]
Integrating over $t\in[0,1]$ and taking expectations, we get $\E[U]\le\E\big[\int_0^1m\,\theta(t)\,dt\big]+3\alpha_2\omega_2$.

\emph{Private offers.} Let $i\in[m]$. Let $Q_i(t)=1/\varepsilon$ if $i\notin M(t)$, and $Q_i(t)=0$ otherwise, and let $V_i$ be the total weight of the matched private offers at $i$. If a private offer at $i$ arrives at time $T$ and is matched, it is matched to $i$. So $i\notin M(T)$, and its weight is $1/\varepsilon=Q_i(T)$. Hence $V_i\le\sum_{T\in\mathcal P_i}Q_i(T)$. Since $Q_i(t)$ is a function of $M(t)$, \Cref{lem:pasta}, applied with intensity $\varepsilon$, gives
\[
\E[V_i]\ \le\ \E\Big[\sum_{T\in\mathcal P_i}Q_i(T)\Big]\ =\ \varepsilon\,\E\Big[\int_0^1Q_i(t)\,dt\Big]\ =\ \E\Big[\int_0^1\one\{i\notin M(t)\}\,dt\Big].
\]
Since $\sum_{i\in[m]}\one\{i\notin M(t)\}=m(1-\theta(t))$, summing over $i$ gives $\E[V]\le\E\big[\int_0^1m(1-\theta(t))\,dt\big]$.

Adding the three bounds, we get
\[
\ALG\ \le\ \sum_{j=0}^{m-1}p(j/m)+\E\Big[\int_0^1m\,\theta(t)\,dt\Big]+3\alpha_2\omega_2+\E\Big[\int_0^1m\big(1-\theta(t)\big)\,dt\Big]\ =\ m+\sum_{j=0}^{m-1}p(j/m)+3\alpha_2\omega_2 . \qedhere
\]
\end{proof}

\begin{proof}[Proof of \Cref{thm:irr-ub}]
By \Cref{lem:ub-prefix,lem:ub-opt},
\[
\frac{\E\big[\OPT^{\mathrm{Pois}}_{\mathbf w}(\mathbf N)\big]}m\ \ge\ 0.17\Big(1-\frac{\sqrt e}2\Big)+0.06\cdot\frac56+1+\big(1-e^{-\varepsilon}\big)\Big(\frac1\varepsilon-1.23\Big)-\frac{2.12}{\sqrt m},
\]
which tends to $2.05+0.17(1-\sqrt e/2)>2.079858$ as $m\to\infty$ and $\varepsilon\to0$. For the online side, $p$ is nonincreasing by \Cref{lem:ub-price}, so $p(j/m)\le m\int_{(j-1)/m}^{j/m}p(\theta)\,d\theta$ for every $j\ge1$. Since $p(0)=\omega_1$, this gives $\sum_{j=0}^{m-1}p(j/m)\le\omega_1+m\int_0^1p(\theta)\,d\theta$. So, by \Cref{lem:ub-online}, every online policy satisfies
\[
\frac\ALG m\ \le\ 1+\int_0^1p(\theta)\,d\theta+\frac{\omega_1+3\alpha_2\omega_2}m .
\]
We compute the integral with \Cref{lem:ub-integral} numerically and get $\int_0^1p(\theta)\,d\theta < 0.458956$. Thus, the right side is less than $1.458956$ for large $m$. Hence, if $m$ is large and $\varepsilon$ is small, every online policy satisfies
\[
\frac{\ALG}{\E\big[\OPT^{\mathrm{Pois}}_{\mathbf w}(\mathbf N)\big]}\ <\ \frac{1.458956}{2.079858}\ <\ 0.70147. \qedhere
\]
\end{proof}

%% file: conclusion.tex
\paragraph{AI methodology.} The authors proposed the overall structure of the routing policies in both models and, for free disposal, the use of residual gains, that is, the weights minus the currently held weights. ChatGPT Astra 6.3 found the demand functions of both policies, namely the demand $e^t$ with free disposal and the cap $\beta$ without disposal, and it developed the complete analysis of both lower bounds. It also found the instance for the upper bound without disposal and developed its analysis. The authors verified all proofs and rewrote the paper almost from scratch with the assistance of Claude Opus 5.5.

Without disposal, our bounds place the optimal competitive ratio between $0.7002$ and $0.70147$. With ChatGPT Astra 6.3, we also found a cap for which \Cref{alg:irr} is $0.70058$-competitive, and an instance on which no online policy is $0.70132$-competitive. We omit these results, since their proofs are long and partly computer-assisted and they narrow the gap only slightly. Further iterations with AI models may improve these constants a little more, at the expense of less readable constructions.

%% file: appendix.tex
\section{Missing Proofs}\label{sec:appendix}

In this section, we provide the missing proofs of the main body.

\input{appendix-prelim}

\input{appendix-no-disposal-lower}

\input{appendix-no-disposal-upper}

%% file: appendix-prelim.tex
\subsection{Proofs Omitted from \texorpdfstring{\Cref{sec:prelims}}{Section 2}}\label{app:prelim}

\begin{proof}[Proof of \Cref{lem:tp}]
Write $\OPT=\OPT^{\mathrm{Exp}}_{g}$ and $\bar g=\max_{S,\,i\in S}g_{i,S}$.

\emph{Monotonicity.} Let $z\le z'$ coordinatewise. The constraints of the servers do not involve the demands, and $\sum_{S\ni i}x_{i,S}\le z_i$ implies $\sum_{S\ni i}x_{i,S}\le z'_i$. So every $x$ that is feasible for $z$ is also feasible for $z'$, and $\OPT(z)\le\OPT(z')$.

\emph{Concavity.} Let $x$ and $x'$ be optimal solutions for $z$ and $z'$, let $\theta\in[0,1]$, and let $y=\theta x+(1-\theta)x'$. Then $y\ge0$, and for every server $S$,
\[
\sum_{i\in S}y_{i,S}\ =\ \theta\sum_{i\in S}x_{i,S}+(1-\theta)\sum_{i\in S}x'_{i,S}\ \le\ \theta\lambda_S+(1-\theta)\lambda_S\ =\ \lambda_S .
\]
In the same way, $\sum_{S\ni i}y_{i,S}\le\theta z_i+(1-\theta)z'_i$ for every job $i$. So $y$ is feasible for $\theta z+(1-\theta)z'$. Since the objective is linear, the value of $y$ is $\theta\OPT(z)+(1-\theta)\OPT(z')$, and therefore $\OPT(\theta z+(1-\theta)z')\ge\theta\OPT(z)+(1-\theta)\OPT(z')$.

\emph{Lipschitz bound.} Suppose first that $z$ and $z'$ differ only in one coordinate $i$, with $z'_i=z_i-\delta$ for some $\delta>0$. Let $x$ be an optimal solution for $z$, and let $r=\sum_{S\ni i}x_{i,S}\le z_i$ be the work received by job $i$. If $r\le z_i-\delta$, then $x$ is feasible for $z'$, and $\OPT(z')\ge\OPT(z)$. Otherwise, scale down the work on job $i$ by the factor $q=(z_i-\delta)/r<1$: let $y_{i,S}=q\,x_{i,S}$ for every server $S\ni i$, and let $y$ agree with $x$ on all other pairs. Then $y\ge0$, the work of every server is at most its work under $x$, the work received by job $i$ is exactly $z_i-\delta$, and the work received by every other job is unchanged. So $y$ is feasible for $z'$, and
\begin{align*}
\OPT(z')\ \ge\ \sum_S\sum_{j\in S}g_{j,S}\,y_{j,S}\ &=\ \OPT(z)-(1-q)\sum_{S\ni i}g_{i,S}\,x_{i,S}\\
&\ge\ \OPT(z)-\bar g\,(1-q)\,r\ \ge\ \OPT(z)-\bar g\,\delta,
\end{align*}
where the last step uses $(1-q)r=r-z_i+\delta\le\delta$. In both cases $\OPT(z')\ge\OPT(z)-\bar g\delta$, and $\OPT(z')\le\OPT(z)$ by monotonicity. Hence $|\OPT(z)-\OPT(z')|\le\bar g\,|z_i-z'_i|$ whenever $z$ and $z'$ differ in a single coordinate $i$. For general $z$ and $z'$, the vectors $z^{(k)}=(z'_1,\dots,z'_k,z_{k+1},\dots,z_m)$, $k=0,\dots,m$, lead from $z^{(0)}=z$ to $z^{(m)}=z'$, and $z^{(k-1)}$ and $z^{(k)}$ differ only in coordinate $k$. By the triangle inequality,
\[
\big|\OPT(z)-\OPT(z')\big|\ \le\ \sum_{k=1}^m\big|\OPT(z^{(k-1)})-\OPT(z^{(k)})\big|\ \le\ \bar g\sum_{k=1}^m|z_k-z'_k| .
\]

(b) For every feasible $x$,
\[
\sum_S\sum_{i\in S}g_{i,S}\,x_{i,S}\ \le\ \sum_S\Big(\max_{i\in S}g_{i,S}\Big)\sum_{i\in S}x_{i,S}\ \le\ \sum_S\lambda_S\max_{i\in S}g_{i,S}. \qedhere
\]
\end{proof}

\begin{proof}[Proof of \Cref{lem:submod}]
The dual of $\OPT^{\mathrm{Exp}}_{g}(z)$ has a variable $p_i\ge0$ for every job $i$ and a variable $q_S\ge0$ for every server $S$, with the constraints $p_i+q_S\ge g_{i,S}$ for every pair $(i,S)$. By linear programming duality, $\OPT^{\mathrm{Exp}}_{g}(z)$ is the minimum of $\sum_iz_ip_i+\sum_S\lambda_Sq_S$ over these $(p,q)$. The constraints do not depend on $z$, and the minimum is attained at one of the finitely many vertices of the feasible region, which proves the second claim. For fixed $p$, the best choice is $q_S=\max_{i\in S}(g_{i,S}-p_i)^+$, so
\[
\OPT^{\mathrm{Exp}}_{g}(z)=\min_{p\in\R^m_+}\Big\{\sum_iz_ip_i+\sum_S\lambda_S\max_{i\in S}\,(g_{i,S}-p_i)^+\Big\}.
\]
Let $p$ and $p'$ attain this minimum for $z$ and $z'$. For every job $i$,
\[
(z_i\vee z'_i)(p_i\wedge p'_i)+(z_i\wedge z'_i)(p_i\vee p'_i)\ \le\ z_ip_i+z'_ip'_i,
\]
since the difference of the two sides is $(z_i-z'_i)(p_i-p'_i)$ if this product is nonnegative, and $0$ otherwise. For every server $S$, the term $\max_{i\in S}(g_{i,S}-p_i)^+$ is nonincreasing in $p$. So at $p\wedge p'$ it equals the larger of its values at $p$ and $p'$, and at $p\vee p'$ it is at most the smaller one. Evaluating the minimized expression at $p\wedge p'$ for the demands $z\vee z'$, and at $p\vee p'$ for the demands $z\wedge z'$, therefore gives $\OPT^{\mathrm{Exp}}_{g}(z\vee z')+\OPT^{\mathrm{Exp}}_{g}(z\wedge z')\le\OPT^{\mathrm{Exp}}_{g}(z)+\OPT^{\mathrm{Exp}}_{g}(z')$.
\end{proof}

\begin{proof}[Proof of \Cref{lem:lex}]
Fix $g$, $z$, $i$, $\delta\ge0$, and write $z'=z+\delta\one_i$, $x=x^{g}(z)$, $x'=x^{g}(z')$. Assume $x'\ne x$, as otherwise there is nothing to prove. Call a pair $(j,S)$ \emph{active} if $g_{j,S}>0$; both solutions vanish on the other pairs.

\emph{Network.} Let $D$ be the directed graph whose nodes are the servers, the jobs and a node $\top$, with a \emph{pair arc} $S\to j$ for every active pair $(j,S)$, an arc $S\to\top$ for every server and an arc $j\to\top$ for every job. Let $A$ be its arc set. A solution $y$ that vanishes on inactive pairs corresponds to $\varphi_y\in\R^A$ with $\varphi_y(S\to j)=y_{j,S}$, $\varphi_y(S\to\top)=\lambda_S-\sum_j y_{j,S}$ and $\varphi_y(j\to\top)=\sum_S y_{j,S}$. Then $y$ is feasible for demands $w$ if and only if $\varphi_y\ge0$, $\varphi_y(j\to\top)\le w_j$ for all $j$, and $\varphi_y$ satisfies the linear conditions (C): the values on the arcs leaving $S$ sum to $\lambda_S$, and at every job the value leaving equals the value entering. We call such vectors \emph{$w$-feasible}. Let $\Theta(\varphi)=\big(\sum g_{j,S}\varphi(S\to j),\varphi(e_1),\dots,\varphi(e_K)\big)$, which is linear in $\varphi$. Then $\varphi:=\varphi_x$ maximizes $\Theta$ lexicographically over the $z$-feasible vectors, and $\varphi':=\varphi_{x'}$ does so over the $z'$-feasible vectors.

\emph{Cycle decomposition.} For each arc $a$ let $\Delta(a):=\varphi'(a)-\varphi(a)\in\R$. Since both vectors satisfy (C), at every server and every job the total of $\Delta$ on the entering arcs equals the total on the leaving arcs. As every arc enters one node and leaves one node, the same holds at $\top$. Let $H$ be the weighted digraph that contains, for every arc $a=(u\to v)$ with $\Delta(a)\neq0$, the arc $u\to v$ if $\Delta(a)>0$ and the reversed arc $v\to u$ if $\Delta(a)<0$, with weight $|\Delta(a)|>0$. By the above, at every node of $H$ the weight entering equals the weight leaving. So starting from any arc and always leaving the current node along some arc, we eventually revisit a node and find a simple directed cycle $C$. Subtracting the smallest weight $\alpha$ on $C$ from all arcs of $C$ keeps every node balanced and deletes at least one arc. Repeating this until $H$ is empty gives simple cycles $C_1,\dots,C_r$ and numbers $\alpha_k>0$ with
\[
\Delta=\sum_{k=1}^r\alpha_k\chi_k ,
\]
where $\chi_k(a)=\pm1$ if $C_k$ uses $a$ forward or reversed, and $\chi_k(a)=0$ otherwise. Each $\chi_k$ satisfies (C) with $\lambda_S$ replaced by $0$. If $\chi_k(a)\neq0$, then $\chi_k(a)$ has the sign of $\Delta(a)$ and $\alpha_k\le|\Delta(a)|$. Moreover, $C_k$ contains a pair arc: $D$ has at most one arc between any two nodes, so $C_k$ has at least three arcs, while every other arc of $D$ touches $\top$ and at most two arcs of $C_k$ do.

\emph{Every cycle uses $i\to\top$ forward.} Fix $k$ and $0<\eta\le\alpha_k$. On every arc, $\varphi'-\eta\chi_k$ and $\varphi+\eta\chi_k$ lie between $\varphi$ and $\varphi'$, and they satisfy (C). Hence both are $z'$-feasible, and $\varphi+\eta\chi_k$ is even $z$-feasible unless $\chi_k(i\to\top)=1$ and $\varphi(i\to\top)+\eta>z_i$. Optimality of $\varphi'$ gives $\Theta(\varphi')-\eta\Theta(\chi_k)\le_{\lex}\Theta(\varphi')$, so $\Theta(\chi_k)\ge_{\lex}0$. Since $\chi_k$ is $\pm1$ on a pair arc, $\Theta(\chi_k)\neq0$, and therefore $\Theta(\chi_k)>_{\lex}0$. Then $\varphi+\eta\chi_k$ beats $\varphi$, so it is not $z$-feasible for any $\eta\in(0,\alpha_k]$. This forces $\chi_k(i\to\top)=1$ (and $\varphi(i\to\top)=z_i$).

\emph{Conclusion.} (b) $\sum_k\alpha_k=\sum_k\alpha_k\chi_k(i\to\top)=\Delta(i\to\top)\le z'_i-z_i=\delta$, so $|x'_e-x_e|=|\Delta(S\to j)|\le\sum_k\alpha_k\le\delta$ for every active pair $e=(j,S)$, and $x'_e=x_e=0$ for the others.
(a) Every $C_k$ leaves $i$ along $i\to\top$. The only other arcs of $H$ at $i$ come from pair arcs $S\to i$, and $C_k$ enters $i$ exactly once. A pair arc used reversed would leave $i$, so $C_k$ enters $i$ through some $S\to i$ used forward. Hence $\chi_k(S\to i)\ge0$ for all $k$ and $S$, and $x'_{i,S}-x_{i,S}=\sum_k\alpha_k\chi_k(S\to i)\ge0$.
Finally, changing the demands one coordinate at a time, (b) and the triangle inequality give $|x^{g}_e(u)-x^{g}_e(u')|\le\sum_j|u_j-u'_j|$ for all $u,u'\in\R^m_+$, so $x^{g}$ is continuous.
\end{proof}

\begin{proof}[Proof of \Cref{obs:rates}]
   Online vertices of type $S$ arrive at rate $\lambda_S$, independently of the past, and each is sent to $i$ with probability $x_{i,S}(t,X)/\lambda_S$, using fresh random bits. By the splitting property, the assignments from $S$ to $i$ therefore form a point process with intensity $x_{i,S}(t,X(t^-))$, where $X(t^-)$ is the state just before time $t$. The demand constraint of the benchmark gives $\sum_{S\ni i}x_{i,S}\le z_i$.
\end{proof}

\begin{proof}[Proof of \Cref{lem:generator}]
Fix a state $X$ and a time $t\in[0,1)$ such that $\Prob[X(t)=X]>0$ and $x(\cdot,X)$ is continuous at $t$, and let $0<\delta\le1-t$. Let $C=\max_{s\in[0,1]}\max_Y|\phi(s,Y)|$, where $Y$ ranges over the states. It is finite, since there are finitely many states and $\phi$ is continuous in $s$.

Online vertices of the empty type have no neighbors and are never assigned, and the state changes only when an online vertex is assigned. Let $M$ be the number of online vertices of nonempty type that arrive during $(t,t+\delta]$, and let $\Lambda=\Lambda([m])$ be their total intensity. The event $X(t)=X$ is determined by the arrivals during $[0,t]$ and the random bits used to route them, so it is independent of the arrivals during $(t,t+\delta]$ and the random bits used to route those. In particular, $M\sim\Pois(\Lambda\delta)$ also conditional on $X(t)=X$. We condition on $X(t)=X$ and distinguish three cases.

If $M=0$, no online vertex is assigned during $(t,t+\delta]$, so $X(t+\delta)=X$.

If $M=1$, which requires $\Lambda>0$, let $U$ be the arrival time and $S$ the type of the arriving vertex. No online vertex is assigned during $(t,U)$, so this vertex finds the state $X$, and the routing rule assigns it to $i\in S$ with probability $x_{i,S}(U,X)/\lambda_S$, using fresh random bits. No other vertex arrives during $(U,t+\delta]$. Hence $X(t+\delta)=X^{i,S}$ if the vertex is assigned to $i$, and $X(t+\delta)=X$ if it is turned away. By superposition, the online vertices of nonempty type arrive at the points of a Poisson process of intensity $\Lambda$, and each of them has type $S$ with probability $\lambda_S/\Lambda$, independently of the arrival times. Given $M=1$, the arrival time $U$ is uniform on $(t,t+\delta]$. Since $\Prob[M=1]=\Lambda\delta e^{-\Lambda\delta}$, the conditional probability, given $X(t)=X$, that $M=1$ and that the arriving vertex has type $S$ and is assigned to $i$ equals
\[
p_{i,S}(\delta):=\Lambda\delta e^{-\Lambda\delta}\cdot\frac{\lambda_S}{\Lambda}\cdot\frac1\delta\int_t^{t+\delta}\frac{x_{i,S}(s,X)}{\lambda_S}\,ds=e^{-\Lambda\delta}\int_t^{t+\delta}x_{i,S}(s,X)\,ds .
\]
If $\lambda_S=0$, then no vertex of type $S$ arrives and $x_{i,S}(s,X)\le\lambda_S=0$, so the right side is the correct value $0$ in this case, too.

If $M\ge2$, we only use that this event has probability $\Prob[M\ge2]=1-e^{-\Lambda\delta}(1+\Lambda\delta)\le(\Lambda\delta)^2$.

Conditional on $X(t)=X$, the event $M=1$ is the disjoint union of the events that the arriving vertex has type $S$ and is assigned to $i$, which have probabilities $p_{i,S}(\delta)$, and the event that it is turned away, which has probability $\Prob[M=1]-\sum_S\sum_{i\in S}p_{i,S}(\delta)$. Hence
\begin{align*}
    &\E\big[\phi(t+\delta,X(t+\delta))\,\big|\,X(t)=X\big]\\
    &\quad=\E\big[\phi(t+\delta,X(t+\delta))\one\{M=0\}\,\big|\,X(t)=X\big]\\
    &\qquad+\E\big[\phi(t+\delta,X(t+\delta))\one\{M=1\}\,\big|\,X(t)=X\big]\\
    &\qquad+\E\big[\phi(t+\delta,X(t+\delta))\one\{M\ge2\}\,\big|\,X(t)=X\big]\\
    &\quad=\Prob[M=0]\,\phi(t+\delta,X)+\sum_S\sum_{i\in S}p_{i,S}(\delta)\,\phi(t+\delta,X^{i,S})\\
    &\qquad+\Big(\Prob[M=1]-\sum_S\sum_{i\in S}p_{i,S}(\delta)\Big)\phi(t+\delta,X)+\E\big[\phi(t+\delta,X(t+\delta))\one\{M\ge2\}\,\big|\,X(t)=X\big]\\
    &\quad=\Big(1-\Prob[M\ge2]-\sum_S\sum_{i\in S}p_{i,S}(\delta)\Big)\phi(t+\delta,X)+\sum_S\sum_{i\in S}p_{i,S}(\delta)\,\phi(t+\delta,X^{i,S})\\
    &\qquad+\E\big[\phi(t+\delta,X(t+\delta))\one\{M\ge2\}\,\big|\,X(t)=X\big]\\
    &\quad=\phi(t+\delta,X)+\sum_S\sum_{i\in S}p_{i,S}(\delta)\big(\phi(t+\delta,X^{i,S})-\phi(t+\delta,X)\big)\\
    &\qquad+\E\big[\phi(t+\delta,X(t+\delta))\one\{M\ge2\}\,\big|\,X(t)=X\big]-\Prob[M\ge2]\,\phi(t+\delta,X)\\
    &\quad=\phi(t+\delta,X)+\sum_S\sum_{i\in S}p_{i,S}(\delta)\big(\phi(t+\delta,X^{i,S})-\phi(t+\delta,X)\big)+R,
\end{align*}
where
\[
R=\E\big[\big(\phi(t+\delta,X(t+\delta))-\phi(t+\delta,X)\big)\one\{M\ge2\}\,\big|\,X(t)=X\big].
\]
The first equality splits according to the value of $M$. The second uses the three cases: $X(t+\delta)=X$ if $M=0$, $X(t+\delta)=X^{i,S}$ if $M=1$ and the arriving vertex has type $S$ and is assigned to $i$, and $X(t+\delta)=X$ if $M=1$ and the arriving vertex is turned away. The third uses $\Prob[M=0]+\Prob[M=1]=1-\Prob[M\ge2]$, the fourth groups the terms with $p_{i,S}(\delta)$, and the last uses $\Prob[M\ge2]=\E[\one\{M\ge2\}\,|\,X(t)=X]$. Since $|\phi|\le C$, we have $|R|\le2C\,\Prob[M\ge2]\le2C(\Lambda\delta)^2$.

We subtract $\phi(t,X)$ from both sides, divide by $\delta$ and let $\delta\to0^+$. The difference $\phi(t+\delta,X)-\phi(t,X)$ gives $\partial_t\phi(t,X)$. Since $e^{-\Lambda\delta}\to1$ and $x(\cdot,X)$ is continuous at $t$, we have $p_{i,S}(\delta)/\delta\to x_{i,S}(t,X)$. Since $\phi$ is continuous in $t$, we have $\phi(t+\delta,X^{i,S})-\phi(t+\delta,X)\to\phi(t,X^{i,S})-\phi(t,X)$. Finally, $|R|/\delta\le2C\Lambda^2\delta\to0$. Hence the limit that defines $(\mathcal L\phi)(t,X)$ exists and equals the right side of~\eqref{eq:generator}.
\end{proof}

%% file: appendix-no-disposal-lower.tex
\subsection{Proofs Omitted from \texorpdfstring{\Cref{sec:irr}}{Section 4}}\label{app:irr}

\begin{proof}[Proof of \Cref{lem:irr-numerics}]
We have $T=0.2998$ and $b=1.094572\ldots$, so $k=2.104421\ldots$ and $kT=0.630905\ldots$, which gives~(a) and~(b). Substituting $y=be^{v-T}$ and $y=\sqrt{b-1}\,v/T$,
\begin{align*}
\int_T^1e^{-h(v)}\,dv&=e\int_b^{1-\log T}\frac{e^{-y}}y\,dy=0.409600\ldots,\\
\int_0^Te^{-h(v)}\,dv&=\frac T{\sqrt{b-1}}\int_0^{\sqrt{b-1}}e^{-y^2}\,dy=0.290611\ldots
\end{align*}
The two values add up to $0.700211\ldots>\Gamma$, which gives~(c).
\end{proof}

%% file: appendix-no-disposal-upper.tex
\subsection{Proofs Omitted from \texorpdfstring{\Cref{sec:irr-ub}}{Section 5}}\label{app:irr-ub}

\begin{proof}[Proof of \Cref{lem:ub-triples}]
Let $j=m-am$. The sets of three offline vertices that do not meet $A$ are the $\binom j3$ such sets in $[m]\setminus A$, so the online vertices of class $2$ with a neighbor in $A$ arrive at total intensity $m\alpha_2\big(1-\binom j3/\binom m3\big)$. Moreover,
\[
(1-a)^3-\frac3m\ \le\ \binom j3\Big/\binom m3\ =\ \frac{j(j-1)(j-2)}{m(m-1)(m-2)}\ \le\ (1-a)^3 .
\]
For the upper bound, the ratio is $0$ if $j<2$, and otherwise $(j-r)/(m-r)\le j/m$ for $r=1,2$. For the lower bound, the ratio is at least $j(j-1)(j-2)/m^3\ge(j^3-3j^2)/m^3\ge(1-a)^3-3/m$.
\end{proof}

\begin{proof}[Proof of \Cref{lem:ub-price}]
Fix $\theta\in[0,1]$. The left side of~\eqref{eq:ub-price} is continuous and nonincreasing in $p$, and it vanishes at $p=\omega_1$. So the set of $p\ge0$ that satisfy~\eqref{eq:ub-price} is a nonempty closed interval that is unbounded above, and $p(\theta)$ is its left endpoint.

Let $\theta\le\theta'$. Then $\rho_k(\theta')\le\rho_k(\theta)$ for every $k$, so the left side of~\eqref{eq:ub-price} at $\theta'$ and $p=p(\theta)$ is at most its value at $\theta$, which is at most $\theta\le\theta'$. Hence $p(\theta)$ satisfies~\eqref{eq:ub-price} at $\theta'$, and $p(\theta')\le p(\theta)$.

For $\theta=0$, every $\rho_k(0)$ is positive, so~\eqref{eq:ub-price} requires $(\omega_k-p)^+=0$ for every $k$. Therefore $p(0)=\omega_1$.
\end{proof}

\begin{proof}[Proof of \Cref{lem:ub-price-formula}]
Fix $\theta\in[0,1)$. For $k\in\{0,1,2,3\}$, consider the sum $\sum_{h\le k}\rho_h(\theta)(\omega_h-p)$, which is $0$ for $k=0$. Fix $p\ge0$, and let $j$ be the number of indices $h$ with $\omega_h>p$. Since $\omega_1>\omega_2>\omega_3$, these are the indices $1,\dots,j$, so the left side of~\eqref{eq:ub-price} equals the sum for $k=j$. Going from the sum for $j$ to the sum for any other $k$ adds terms $\rho_h(\theta)(\omega_h-p)$ with $\omega_h\le p$ if $k>j$, and removes terms with $\omega_h>p$ if $k<j$. In both cases the sum does not increase, so the left side of~\eqref{eq:ub-price} is the largest of the four sums. Hence $p$ satisfies~\eqref{eq:ub-price} exactly when every sum is at most $\theta$.

For $k\ge1$, the sum for $k$ is linear in $p$ with slope $-\sum_{h\le k}\rho_h(\theta)$, which is negative since $\rho_1(\theta)>0$. So it is at most $\theta$ exactly when $p\ge P_k(\theta)$. The sum for $k=0$ is $0\le\theta$. Therefore the least $p\ge0$ that satisfies~\eqref{eq:ub-price} is $\max\{0,P_1(\theta),P_2(\theta),P_3(\theta)\}$.
\end{proof}

\begin{proof}[Proof of \Cref{lem:ub-integral}]
Let $\omega_4=0$. For $k\in\{1,2,3\}$, let $s_k(\theta)=\sum_{h\le k}\rho_h(\theta)(\omega_h-\omega_{k+1})$, which is the left side of~\eqref{eq:ub-price} at $p=\omega_{k+1}$. Each $s_k$ is nonincreasing in $\theta$, so $\theta-s_k(\theta)$ is strictly increasing. It is negative at $\theta=0$, and it is positive at $\theta=1$, since $s_1(1)=s_2(1)=0$ and $s_3(1)=\alpha_3\omega_3<1$. So $\theta=s_k(\theta)$ has a unique solution in $(0,1)$; for $k=1,2,3$ these are $x_1,x_2,x_3$. Moreover, $s_k<s_{k+1}$ on $[0,1)$, since $\omega_{k+1}>\omega_{k+2}$ and $\rho_1>0$ there, so $x_1<x_2<x_3$.

By \Cref{lem:ub-price}, the set of $p\ge0$ that satisfy~\eqref{eq:ub-price} is $[p(\theta),\infty)$. So $p(\theta)\le\omega_{k+1}$ exactly when $s_k(\theta)\le\theta$, that is, exactly when $\theta\ge x_k$. In particular, $p=0$ on $[x_3,1]$, and $\omega_{k+1}\le p(\theta)\le\omega_k$ for $\theta\in[x_{k-1},x_k]$. For such $\theta$ and for $p\in[\omega_{k+1},\omega_k]$, the left side of~\eqref{eq:ub-price} equals $\sum_{h\le k}\rho_h(\theta)(\omega_h-p)$, which is continuous and strictly decreasing in $p$. If $p(\theta)>0$, the minimality of $p(\theta)$ therefore gives $\sum_{h\le k}\rho_h(\theta)(\omega_h-p(\theta))=\theta$, that is, $p(\theta)=P_k(\theta)$. If $p(\theta)=0$, then $k=3$ and $\theta=x_3$, and $P_3(x_3)=0$ by the definition of $x_3$. Hence $p=P_k$ on $[x_{k-1},x_k]$.

Finally, $P_1(\theta)=\omega_1-\theta/\big(\alpha_1(1-\theta)\big)$ and $\theta/(1-\theta)=1/(1-\theta)-1$, so $\int_0^{x_1}P_1(\theta)\,d\theta=\omega_1x_1+\big(x_1+\log(1-x_1)\big)/\alpha_1$.
\end{proof}

\begin{proof}[Proof of \Cref{lem:pasta}]
For convenience, we let the online vertices keep arriving after time $1$, at the same intensities; these arrivals play no role. Let $\Lambda=\sum_{S'}\lambda_{S'}$ be the total intensity of all types. We use the following standard facts about Poisson processes. The arrival times of all types together form a Poisson process of intensity $\Lambda$. Denote them by $\tau_1<\tau_2<\cdots$, and let $\tau_0=0$. The times $\tau_1-\tau_0,\ \tau_2-\tau_1,\dots$ between consecutive arrivals are independent and exponential with rate $\Lambda$. Moreover, every arrival has type $S$ with probability $\lambda_S/\Lambda$, independently of the arrival times and of the types of the other arrivals.

Fix $l\ge1$. The history up to time $\tau_{l-1}$ consists of the first $l-1$ arrival times, the types of these arrivals, and the choices of the policy at these arrivals. The policy chooses using only the past and, possibly, randomness that is independent of the arrivals. So the time $\tau_l-\tau_{l-1}$ and the type of the $l$-th arrival are independent of the history up to time $\tau_{l-1}$. That is, given this history, $\tau_l-\tau_{l-1}$ is exponential with rate $\Lambda$, and the $l$-th arrival has type $S$ with probability $\lambda_S/\Lambda$, independently of $\tau_l-\tau_{l-1}$.

Offline vertices are matched only at arrival times. So, for every $t\in(\tau_{l-1},\tau_l]$, the set $M(t)$ consists of the offline vertices that are matched at the first $l-1$ arrivals. Hence $Q$ is constant on $(\tau_{l-1},\tau_l]$. Denote its value there by $Q_l$. Then $Q_l$ is determined by the history up to time $\tau_{l-1}$, and $Q(\tau_l)=Q_l$.

We now write both sides of the lemma as sums over $l$. Let $c_l=\max\{0,1-\tau_{l-1}\}$. The $l$-th arrival occurs in $[0,1]$ exactly when $\tau_l-\tau_{l-1}\le c_l$, and the interval $(\tau_{l-1},\tau_l]\cap[0,1]$ has length $\min\{\tau_l-\tau_{l-1},c_l\}$. Only finitely many arrivals occur in $[0,1]$, so the disjoint intervals $(\tau_{l-1},\tau_l]$, $l\ge1$, cover $(0,1]$. Hence the sum of $Q$ over the arrival times of type $S$ in $[0,1]$ is
\[
\sum_{l\ge1}Q_l\cdot\one\big\{\text{the $l$-th arrival has type $S$, and }\tau_l-\tau_{l-1}\le c_l\big\},
\]
and
\[
\int_0^1Q(t)\,dt\ =\ \sum_{l\ge1}Q_l\cdot\min\{\tau_l-\tau_{l-1},c_l\}.
\]

Fix $l\ge1$, and condition on the history up to time $\tau_{l-1}$. Then $Q_l$ and $c_l$ are fixed. By the second paragraph, the $l$-th arrival has type $S$ and satisfies $\tau_l-\tau_{l-1}\le c_l$ with probability
\[
\frac{\lambda_S}\Lambda\,\Pr\big[\tau_l-\tau_{l-1}\le c_l\big]\ =\ \frac{\lambda_S}\Lambda\big(1-e^{-\Lambda c_l}\big).
\]
Moreover, since g for every random variable $X\ge0$ and every $c\ge0$,
\[
\E\big[\min\{\tau_l-\tau_{l-1},c_l\}\big]\ =\ \int_0^{c_l}e^{-\Lambda s}\,ds\ =\ \frac{1-e^{-\Lambda c_l}}\Lambda .
\]
So the conditional expectation of the $l$-th term of the first sum is $\lambda_S$ times the conditional expectation of the $l$-th term of the second sum. Taking expectations, the same holds for the unconditional expectations. All terms are nonnegative, so the expectation of each sum is the sum of the expectations of its terms. Summing over $l\ge1$ proves the lemma.
\end{proof}